\documentclass[journal]{IEEEtran}

\usepackage{amsmath}
\usepackage{amssymb}
\usepackage{amsthm}
\usepackage{booktabs}
\usepackage{algorithm}
\usepackage{algorithmic}
\usepackage{graphicx}
\usepackage{microtype}
\usepackage{url}

\usepackage{cite}
\usepackage{fancyhdr}
\fancypagestyle{ieeeheader}{\fancyhf{}
  \fancyhead[L]{\footnotesize IEEE INTERNET OF THINGS JOURNAL, VOL. XX, NO. X, 2026}
  \fancyhead[R]{\footnotesize\thepage}}
\newtheorem{definition}{Definition}
\newtheorem{lemma}{Lemma}
\newtheorem{theorem}{Theorem}
\newtheorem{proposition}{Proposition}
\newtheorem{corollary}{Corollary}
\newtheorem{remark}{Remark}
\newtheorem{assumption}{Assumption}

\begin{document}

\title{A Network Calculus Framework for Worst-Case Adversarial Defense Guarantees in Lightweight Network Intrusion Detection Systems}

\author{Md Mehedi Hasan, Rafiqul Islam, Quazi Mamun, Md Zahidul Islam%
\thanks{Corresponding author: Md Mehedi Hasan.}%
\thanks{M. M. Hasan, R. Islam, and Q. Mamun are with the School of Computing, Mathematics and Engineering, Charles Sturt University, Albury, NSW, Australia, and are members of the Connectivity Innovation Network (CIN) (e-mail: mhasan@csu.edu.au; mislam@csu.edu.au; qmamun@csu.edu.au). ORCID: M. M. Hasan, 0000-0002-2081-6125; R. Islam, 0000-0001-8317-5727; Q. Mamun, 0000-0003-2196-7651.}%
\thanks{M. Z. Islam is with the School of Computing, Mathematics and Engineering, Charles Sturt University, Bathurst, NSW, Australia (e-mail: zislam@csu.edu.au; ORCID: 0000-0002-4868-4945).}}

\maketitle
\thispagestyle{ieeeheader}

\begin{abstract}
Machine-learning-based network intrusion detection systems (NIDS) are usually judged by recall and precision. These flow-count metrics can stay almost unchanged while the volume of undetected malicious traffic varies greatly. This paper bounds that volume in the worst case using network calculus. We model the adversary as any traffic process with a bounded burst and rate, and the detector as a system with a guaranteed service rate. From this model we derive a closed-form bound on the undetected malicious backlog and a bound on the detection delay. We prove that the delay bound decreases strictly as the service rate grows. Motivated by this result, we propose an adaptive detection threshold that depends on payload size. Its service rate is never lower than that of a static threshold, even if the adversary manipulates payload size. We evaluate the policy on two datasets, four detector architectures, a Raspberry Pi~5 and six crafted evasion attacks. It never increased the median backlog. It reduced the backlog by 25.8--100\% in the five scenarios where the static policy leaves a backlog, at a precision cost of at most 0.23 percentage points. The gain in the delay bound is small (0.89\%) and not statistically significant. Under crafted evasion, the policy caught up to 67.4\% of the flows that evaded the static policy. Finally, a hardware-grounded check finds one case where the stability condition fails, so no finite bound exists.
\end{abstract}


\section{Introduction}
\label{sec:introduction}

Machine-learning-based network intrusion detection systems (NIDS) are a standard component of network defense, valued for identifying previously unseen attacks without hand-crafted signatures. They are, however, vulnerable to adversarially crafted or naturally atypical traffic: feature-space attacks reach high evasion rates against deployed detectors~\cite{wang2024progen,zhang2025explainable,alhussien2024constraining}, and a growing body of work proposes defenses that improve detection under specific, enumerated attacks~\cite{roshan2024boosting,hu2025tnd,he2024nidsvis,kumar2025nidsda}. A smaller body of work seeks certified guarantees, for instance that an individual prediction is stable under every perturbation inside a bounded region~\cite{huang2025dimensional}. Both paradigms share a limitation for intrusion detection: they judge the correctness of isolated predictions rather than the cumulative behavior of a detector on a continuous, adversarially influenced traffic stream.

The distinction matters because flow-count accuracy can hide large variation in the volume of malicious traffic that goes undetected. A detector that classifies most malicious flows correctly may still miss a few high-payload flows entirely, and two configurations with near-identical recall can differ by an order of magnitude in the byte-weighted volume they miss (Section~\ref{sec:results}). A defense judged only by recall and precision may therefore look adequate while leaving a high-consequence class of traffic unprotected.

Intrusion detection is, moreover, a streaming problem. Flows arrive continuously, a missed flow is not an isolated error but adds to an undetected volume that accumulates until it is eventually identified, and the operator's concern is how much malicious traffic is in the network undetected at a given moment and for how long. A fixed decision threshold applies one operating point to every flow, so that a probe of a few bytes and a transfer of several megabytes are treated alike, although their potential impact differs by orders of magnitude. Three gaps follow. First, current defenses offer no deterministic bound on the cumulative consequence of missed detections that holds for \emph{every} traffic pattern of an admissible class. Second, defenses evaluated against enumerated attack instantiations give no assurance for attacks that were not enumerated, whereas a guarantee stated over a class of arrival processes covers any attack technique that conforms to it. Third, detectors are increasingly deployed on resource-constrained edge hardware, where defenses that rely on retraining, large ensembles or additional inference stages may be impractical, so that a defense must also be cheap to evaluate per flow.

We address this gap with network calculus~\cite{cruz1991calculus,cruz1991calculusII,leboudec1998application}, a deterministic min-plus framework that bounds backlog and delay in queuing systems under worst-case traffic. It suits the problem for two reasons. First, it characterizes a system against an entire admissible class of inputs, here every adversary conforming to a burst-and-rate envelope, rather than one observed traffic realization; this is a worst-case guarantee in the spirit of certified robustness~\cite{huang2025dimensional}, but applied to a cumulative temporal quantity instead of a single prediction. Second, its results link a service guarantee directly to backlog and delay bounds, which gives a formal target for asking whether an \emph{adaptive} defense provably improves on a static one. Recent network calculus research is concentrated on performance engineering, such as time-sensitive and vehicular networks~\cite{tabatabaee2024drr,wang2026tsn}, and has seen little use for adversarial detection.

This paper makes the following contributions.

\begin{itemize}
\item \textbf{C1 -- A network-calculus threat model.} An adversary is any malicious traffic process constrained by a leaky-bucket arrival curve, and a detector is a system offering a rate-latency service curve, so the threat is defined without modeling the packet-level mechanism of the attack (Section~\ref{sec:threat_model}).

\item \textbf{C2 -- A worst-case bound on undetected backlog.} We derive a closed-form bound (Theorem~\ref{thm:backlog_bound}) and show that backlog decomposes additively across flow classes (Lemma~\ref{lem:additivity}), which formalizes the byte-weighting rationale.

\item \textbf{C3 -- A delay bound sensitive to the service rate.} We prove that the worst-case delay bound (Theorem~\ref{thm:delay_bound}) is strictly decreasing in the guaranteed service rate (Corollary~\ref{cor:monotonicity}), whereas the backlog bound is insensitive to it when the latency is zero (Corollary~\ref{cor:zero_latency}).

\item \textbf{C4 -- An adaptive, payload-size-indexed defense.} The decision threshold varies with flow payload size (Section~\ref{sec:proposed_defense}); its service rate is guaranteed to match or exceed that of a static threshold (Lemma~\ref{lem:threshold_monotonicity}), also against an adversary that manipulates the payload size used for threshold selection (Corollary~\ref{cor:size_gaming}).

\item \textbf{C5 -- Broad empirical validation.} We evaluate two datasets, seven attack scenarios, four detector architectures, a Raspberry Pi~5 deployment and six crafted evasion attacks, including a hardware-grounded case in which the stability condition fails, corroborated by two independent estimation methods (Section~\ref{sec:results}).
\end{itemize}

The idea behind the defense can be stated in one sentence: the delay bound derived from the framework improves as the guaranteed service rate grows, and the service rate grows as the decision threshold is lowered, so lowering the threshold more aggressively for the payload-bearing flows that carry most of the byte-weighted risk should tighten the guarantee at little cost in precision. The defense operates on the output of any probabilistic classifier and adds only a comparison of the payload size with two precomputed scalars per flow, which suits edge deployment.

The evaluation yields a consistent but nuanced picture. The adaptive policy never increased the median backlog and reduced it substantially wherever the static detector had room to improve, for example by $68.9\%$ on CICIDS2017 WebAttack, at a precision cost of at most $0.23$ percentage points. The corresponding improvement of the worst-case delay bound is far smaller ($0.89\%$ on the only scenario in which it differs) and not statistically significant, which is reported here as a finding about the gap between typical-case and worst-case behavior and not as a defect. The framework also identifies a boundary case, CSE-CIC-IDS2018 WebAttack, in which the stability condition fails under a hardware-grounded estimate and no finite guarantee applies to either policy, and under crafted evasion the additional catch rate of the adaptive policy is strongly associated with the attack's tendency to perturb payload size.

Section~\ref{sec:related_work} reviews related work, Sections~\ref{sec:preliminaries}--\ref{sec:theoretical_framework} develop the framework, Section~\ref{sec:proposed_defense} presents the defense, and Sections~\ref{sec:experimental_setup}--\ref{sec:conclusion} report the evaluation, discussion and conclusions.

\section{Related Work}
\label{sec:related_work}

The present work sits at the intersection of four literatures. We review adversarial attacks and defenses for NIDS (Section~\ref{subsec:rw_aml}), formal guarantees, both certified robustness and network calculus (Section~\ref{subsec:rw_certified}), and adaptive, edge-deployed and generative detectors (Section~\ref{subsec:rw_adaptive}), and then position the present work against them (Section~\ref{subsec:rw_gap}).

\subsection{Adversarial Machine Learning for Network Intrusion Detection}
\label{subsec:rw_aml}

Learned detectors can be evaded by perturbing flow features. ProGen generates projection-based adversarial attacks against NIDS~\cite{wang2024progen}, an explainability-guided attack transfers across ML-based detectors~\cite{zhang2025explainable}, and attacks constrained to remain feasible have been analyzed together with their transferability and defenses~\cite{alhussien2024constraining}. Generative models are also used for evasion, for example a reinforcement-learning-based evasion GAN for botnet detection~\cite{randhawa2024evasion}, and adversarial SQL-injection detection has been studied for application-layer traffic~\cite{yu2026sqli}. On the defense side, Roshan and Zafar~\cite{roshan2024boosting} propose a two-phase defense against untargeted white-box optimization attacks that combines adversarial-example detection with a retraining phase. Hu et al.~\cite{hu2025tnd} propose TND, a two-stage non-invasive defense that first filters adversarial examples with locality-sensitive hashing and then applies a contrastive-learning-optimized denoising autoencoder, targeting the overhead constraints of online deployment. Other defenses improve generalized robustness~\cite{he2024nidsvis}, detect functionality-preserving adversarial examples with deep autoencoders~\cite{kumar2025nidsda}, preserve robustness in transfer learning~\cite{huang2025card}, guard individual samples at inference~\cite{chen2026sage}, add adversarial samples to incremental training~\cite{wu2025incremental}, detect adversarial inputs by GAN-based reconstruction~\cite{sun2025gan} or runtime power analysis~\cite{paul2026advscan}, combine ensembles for robustness~\cite{awad2025ensemble} or probe adversarial fragility with noise~\cite{daga2026noise}; resilience is also pursued in federated settings~\cite{arimanda2026flids}. These works evaluate defenses mainly by detection accuracy under enumerated attack instantiations, a paradigm contrasted below with certified and deterministic guarantees.

\subsection{Formal Guarantees: Certified Robustness and Network Calculus}
\label{subsec:rw_certified}
\label{subsec:rw_nc}

\emph{Certified robustness.} A smaller body of work seeks guarantees over a defined perturbation space. Huang et al.~\cite{huang2025dimensional} propose dimensional robustness certification for deep neural networks in NIDS, and uncertainty decomposition with Bayesian ensemble transformers supports trustworthy intrusion detection~\cite{li2026bayesian}. This line is close in spirit to our objective of a guarantee over an entire admissible adversary class, but it certifies a per-sample prediction under bounded input perturbation: it answers whether a single decision can change, not how much malicious traffic accumulates undetected over a stream. The two views are therefore complementary: one concerns the stability of individual predictions, the other the cumulative consequence of those that are wrong.

\emph{Network calculus.} Network calculus~\cite{cruz1991calculus,cruz1991calculusII,leboudec1998application} complements classical stability results for queueing networks~\cite{chang1994stability} and remains under active development for time-sensitive and vehicular networks, where worst-case delay bounds are derived for scheduling disciplines such as deficit round-robin~\cite{tabatabaee2024drr} and for in-vehicle networks~\cite{wang2026tsn}, and in stochastic form for tail-delay analysis~\cite{wang2026tail}. In these works the service element is a scheduler or a link and the arrival process is ordinary, non-adversarial traffic. We instead treat the \emph{detector} as the service element, the correctly identified byte volume as its output and the malicious traffic as the arrival process. To our knowledge, deriving worst-case guarantees on detection performance under an adversarial arrival model remains largely unexplored, which is the gap addressed here.

\subsection{Adaptive, Edge-Deployed and Generative Detectors}
\label{subsec:rw_adaptive}
\label{subsec:rw_edge}

\emph{Adaptive defenses.} Some defenses adapt at inference time. Paya et al.~\cite{paya2024apollon} propose Apollon, which uses a diverse classifier ensemble and a multi-armed bandit with Thompson sampling to select, per input and in real time, the classifier or combination most likely to resist the observed adversary, without retraining or degrading benign performance. Moving-target defenses randomize the deployed model against adversarial malware~\cite{rashid2025mtd} or adapt it to drift in intrusion detection~\cite{hao2026morph}, and online detectors adapt to concept drift~\cite{shyaa2026igpc}, degraded telemetry~\cite{altay2026streaming} or newly appearing attacks through active learning~\cite{wu2024zeroday}. These mechanisms adapt the model, its parameters or the choice among models. Apollon adapts \emph{which classifier} is queried, whereas the present work adapts the \emph{decision threshold} applied to a fixed classifier, which makes the two complementary, and the run-time cost of the adaptation is a comparison with two precomputed scalars.

\emph{Edge-deployed and generative detectors.} A separate strand targets deployability on constrained hardware without an explicit adversarial threat model, through compact or federated models~\cite{wang2024s2cgan,saleem2026fewshot,villafranca2025edge,benaddi2025lightweight}, deployable lightweight ML across network layers~\cite{panopio2026deployable}, reliability-aware flow-level detection~\cite{keskin2026reliability}, neural-architecture-searched tinyML~\cite{ortiz2026nas} and knowledge distillation~\cite{wang2026distill}. Generative models are used to counter class imbalance and improve detection~\cite{ding2024tmggan,zhao2024gan,li2024vaegan}, and multi-task and explainable frameworks address heterogeneous and interpretable detection~\cite{dong2026multitask,li2026candice}. Detectors for the attack families studied here, volumetric DDoS~\cite{doriguzzi2024flad,anley2024robust,anley2025felacs,hnamte2024ddos}, web-application attacks~\cite{fathi2025sqli} and anomalous traffic~\cite{shafir2026nf,rajkumar2025deepelm,malini2024sdn}, likewise report empirical accuracy and efficiency. As far as we can tell from their evaluations, none of these works reports a deterministic performance guarantee under an adversarial traffic model. Because the proposed policy needs only a scalar score in $[0,1]$, it can be layered on any of these detectors that outputs such a score, without modifying them.

\subsection{Positioning of the Present Work}
\label{subsec:rw_gap}

Table~\ref{tab:related_comparison} compares representative works along four dimensions: the type of robustness guarantee, whether the defense adapts at inference time, whether it is validated on edge hardware, and the adversary class.

\begin{table*}[t]
\centering
\caption{Qualitative comparison with representative related work, as reported in each cited work.}
\label{tab:related_comparison}
\footnotesize
\begin{tabular}{p{2.5cm}p{1.5cm}p{3.0cm}p{3.0cm}p{2.3cm}p{3.4cm}}
\toprule
Work & Domain & Guarantee type & Adaptive at inference & Edge-hardware validated & Adversary class \\
\midrule
Roshan and Zafar~\cite{roshan2024boosting} & NIDS & Empirical (attack-specific) & No (retraining-based) & Not reported & Untargeted white-box perturbation \\
Hu et al.~\cite{hu2025tnd} & NIDS & Empirical (attack-specific) & No (filtering pipeline) & Not reported & Crafted feature perturbation \\
Huang et al.~\cite{huang2025dimensional} & NIDS & Certified (per-sample) & No & Not reported & Bounded input perturbation \\
Paya et al.~\cite{paya2024apollon} & NIDS & Empirical (attack-specific) & Yes (classifier selection) & Not reported & Adaptive black-box evasion \\
Tabatabaee et al.~\cite{tabatabaee2024drr} & Networking & Deterministic (worst-case) & No & Not reported & Not applicable (non-adversarial) \\
\textbf{This work} & NIDS & \textbf{Deterministic (worst-case, streaming)} & \textbf{Yes (threshold selection)} & \textbf{Yes (RPi 5)} & \textbf{Bounded-rate stream (subsumes crafted perturbation)} \\
\bottomrule
\end{tabular}
\end{table*}

Three observations follow. First, the dominant evaluation paradigm for NIDS defenses (Section~\ref{subsec:rw_aml}) is empirical accuracy under enumerated attacks, which Section~\ref{sec:results} shows can stay stable while a byte-weighted notion of worst-case risk varies substantially. Second, certified robustness for NIDS (Section~\ref{subsec:rw_certified}) certifies individual predictions, a static per-sample guarantee, whereas this work certifies a cumulative temporal quantity under a bounded arrival process. Third, network calculus (Section~\ref{subsec:rw_nc}) supplies the deterministic machinery such a streaming guarantee needs, but has not been applied to adversarial detection. The present work combines the three: it adopts a byte-weighted streaming notion of risk, formalizes adversary and detector in network calculus (Sections~\ref{sec:threat_model}--\ref{sec:theoretical_framework}), and proposes an adaptive per-flow defense (Section~\ref{sec:proposed_defense}) evaluated against the resulting guarantees (Section~\ref{sec:results}).

\section{Preliminaries}
\label{sec:preliminaries}

Network calculus bounds the backlog and delay of a system from constraints on its input and guarantees on its capacity, without distributional or average-case assumptions~\cite{cruz1991calculus,cruz1991calculusII,leboudec1998application}. This is what separates the guarantees pursued here from the average-case metrics, such as recall, that dominate the intrusion detection literature and that, as Section~\ref{sec:results} shows, can conceal large variation in worst-case behavior. We introduce the min-plus operators and the arrival and service curves, specialize them to the affine and rate-latency forms used throughout, and recall the classical backlog and delay bounds.

\subsection{Min-Plus Algebra, Arrival and Service Curves}
\label{subsec:minplus}

Let $\mathbb{R}_+ \triangleq [0,\infty)$ and let $\mathcal{F}$ be the set of \emph{wide-sense increasing} functions $f : \mathbb{R}_+ \to \mathbb{R}_+ \cup \{\infty\}$ with $f(0) = 0$. Every cumulative process in this paper, and every curve bounding one, belongs to $\mathcal{F}$. For $f, g \in \mathcal{F}$ the \emph{min-plus convolution} is
\begin{equation}
\label{eq:minplus_conv}
(f \otimes g)(t) \;\triangleq\; \inf_{0 \leq s \leq t} \big[ f(t-s) + g(s) \big], \qquad t \geq 0 .
\end{equation}
The triple $(\mathcal{F}, \wedge, \otimes)$ is a commutative dioid: $\otimes$ is associative, commutative and monotone~\cite{leboudec1998application}.

Let $A : \mathbb{R}_+ \to \mathbb{R}_+$ be the cumulative traffic (bytes) generated by a process up to time $t$, with $A \in \mathcal{F}$.

\begin{definition}[Arrival curve]
\label{def:arrival_curve}
A process $A$ is constrained by an arrival curve $\alpha \in \mathcal{F}$, written $A \sim \alpha$, if for all $t \geq 0$ and $\tau \geq 0$,
\begin{equation}
\label{eq:arrival_curve}
A(t+\tau) - A(t) \;\leq\; \alpha(\tau).
\end{equation}
\end{definition}

Equation~\eqref{eq:arrival_curve} bounds the volume injected in \emph{every} window of length $\tau$, wherever it starts. It is a constraint on the whole admissible set of processes conforming to $\alpha$, not on one realization, which is why Section~\ref{sec:threat_model} can model an adversary as an arbitrary conforming process and why the guarantees of Section~\ref{sec:theoretical_framework} hold even for a traffic pattern chosen to maximize harm.

Let $D : \mathbb{R}_+ \to \mathbb{R}_+$ be the cumulative traffic correctly processed up to time $t$, with $D \in \mathcal{F}$ and $D(t) \leq A(t)$.

\begin{definition}[Service curve]
\label{def:service_curve}
A system offers a service curve $\beta \in \mathcal{F}$ to an input $A$ if its output satisfies
\begin{equation}
\label{eq:service_curve}
D \;\geq\; A \otimes \beta, \qquad\text{i.e.,}\quad D(t) \geq \inf_{0 \leq s \leq t} \big[ A(s) + \beta(t-s) \big]\ \ \forall t\ge 0 .
\end{equation}
\end{definition}

Equation~\eqref{eq:service_curve} is a \emph{guarantee} that lower-bounds capacity for any input. Its direction is dual to Definition~\ref{def:arrival_curve}: $\alpha$ must dominate every admissible realization of $A$, whereas $\beta$ must be dominated by every admissible realization of $D$. This asymmetry fixes the curve-fitting procedure of Lemma~\ref{lem:envelope}, where $\alpha$ is the tightest \emph{upper} envelope of the measurements and $\beta$ the tightest \emph{lower} envelope.

\begin{remark}[Compositional guarantees]
\label{rem:concatenation}
Stages offering $\beta_1,\dots,\beta_n$ in series offer $\beta_1 \otimes \cdots \otimes \beta_n$ end to end~\cite{leboudec1998application}. The feature-extraction, classification and thresholding stages of Section~\ref{sec:proposed_defense} can therefore be treated as one element with a single service curve.
\end{remark}

\subsection{Affine and Rate-Latency Specializations}
\label{subsec:specialization}

We adopt the two canonical closed-form curves of the literature.

\begin{definition}[Leaky-bucket arrival curve]
\label{def:leaky_bucket}
With $\sigma, \rho \geq 0$,
\begin{equation}
\label{eq:leaky_bucket}
\alpha_{\sigma,\rho}(\tau) = \sigma + \rho\tau, \qquad \tau > 0,
\end{equation}
and $\alpha_{\sigma,\rho}(0) = 0$. The parameter $\sigma$ bounds the instantaneous burst and $\rho$ the sustained rate.
\end{definition}

\begin{definition}[Rate-latency service curve]
\label{def:rate_latency}
With $R, T \geq 0$,
\begin{equation}
\label{eq:rate_latency}
\beta_{R,T}(\tau) = R \cdot (\tau - T)_{+}, \qquad (x)_{+} \triangleq \max(x,0).
\end{equation}
The parameter $T$ bounds the initial latency and $R$ the guaranteed processing rate thereafter.
\end{definition}

The parameters are estimated from measured traffic and detector behavior, subject to the dominance requirements above (Lemma~\ref{lem:envelope}).

\subsection{Classical Backlog and Delay Bounds}
\label{subsec:classical_bounds}

The following two results are standard~\cite{cruz1991calculus,cruz1991calculusII,leboudec1998application} and recalled without proof.

\begin{proposition}[Backlog bound]
\label{prop:classical_backlog}
If $A \sim \alpha$ and the system offers service curve $\beta$, then $Q(t) \triangleq A(t) - D(t)$ satisfies, for all $t \geq 0$,
\begin{equation}
\label{eq:classical_backlog}
Q(t) \;\leq\; \sup_{\tau \geq 0} \big[ \alpha(\tau) - \beta(\tau) \big] \;\triangleq\; v(\alpha,\beta),
\end{equation}
the \emph{vertical deviation} between $\alpha$ and $\beta$.
\end{proposition}

\begin{proposition}[Delay bound]
\label{prop:classical_delay}
If, in addition, the system is loss-free and serves traffic in arrival order, the delay $d(t)$ of traffic arriving at time $t$ satisfies
\begin{equation}
\label{eq:classical_delay}
d(t) \;\leq\; \sup_{\tau \geq 0} \inf \big\{ d \geq 0 : \alpha(\tau) \leq \beta(\tau+d) \big\} \;\triangleq\; h(\alpha,\beta),
\end{equation}
the \emph{horizontal deviation} between $\alpha$ and $\beta$.
\end{proposition}

Section~\ref{sec:threat_model} identifies $Q(t)$ with the undetected malicious backlog and $d(t)$ with the time to detection, and Section~\ref{sec:theoretical_framework} derives the closed forms of $v$ and $h$ for the curves of Section~\ref{subsec:specialization}.

\section{Threat Model}
\label{sec:threat_model}

This section formalizes the adversary and the detector in the framework of Section~\ref{sec:preliminaries} and states the worst-case risk that Section~\ref{sec:theoretical_framework} bounds. The model describes the \emph{temporal and volumetric behavior} of malicious traffic, not the packet-level technique that produces it, so the guarantees hold for any traffic-generating process that satisfies the stated constraints.

\begin{figure*}[!t]
\centering
\includegraphics[width=\textwidth]{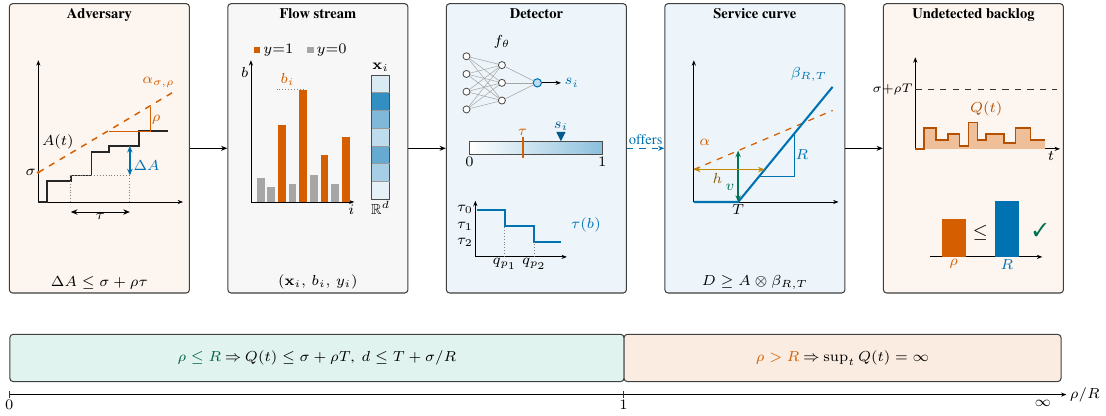}
\caption{System and threat model. Malicious traffic $A(t)$, enclosed by the arrival curve $\alpha_{\sigma,\rho}$ (Assumption~\ref{ass:adversary}), reaches a detector that offers the service curve $\beta_{R,T}$ (Assumption~\ref{ass:detector}). The identified part is $D(t)$ and the undetected backlog is $Q(t)=A(t)-D(t)$, which is bounded by $\sigma+\rho T$ when $\rho\le R$ (Theorem~\ref{thm:backlog_bound}) and unbounded otherwise.}
\label{fig:threat_model}
\end{figure*}

\subsection{System Model}
\label{subsec:system_model}

Traffic is observed as a sequence of flows indexed by arrival order or, where timestamps exist, by arrival time. Flow $i$ has a feature vector $\mathbf{x}_i \in \mathbb{R}^d$, a label $y_i \in \{0,1\}$ ($y_i=1$ malicious) and a payload size $b_i \geq 0$ in bytes. A detector is a function $f_\theta : \mathbb{R}^d \to [0,1]$ that outputs an estimated probability of maliciousness; with a threshold $\tau \in [0,1]$ its prediction is
\begin{equation}
\label{eq:decision_rule}
\hat{y}_i \;=\; \mathbf{1}\big[ f_\theta(\mathbf{x}_i) \geq \tau \big].
\end{equation}
Equation~\eqref{eq:decision_rule} is the \emph{static} rule analyzed in Sections~\ref{sec:theoretical_framework} and~\ref{sec:results}; Section~\ref{sec:proposed_defense} generalizes $\tau$ to a function of $b_i$.

\subsection{Adversary Model}
\label{subsec:adversary_model}

Let $A(t)$ be the cumulative bytes carried by malicious flows ($y_i=1$) that have arrived up to time $t$.

\begin{assumption}[Bounded-rate adversary]
\label{ass:adversary}
The malicious byte process $A$ is constrained by a leaky-bucket arrival curve (Definition~\ref{def:leaky_bucket}) with parameters $(\sigma, \rho)$:
\begin{equation}
\label{eq:adversary_constraint}
A(t+\tau) - A(t) \;\leq\; \sigma + \rho\tau, \qquad \forall\, t,\tau \geq 0.
\end{equation}
\end{assumption}

Assumption~\ref{ass:adversary} defines the \emph{admissible set} of all malicious byte processes with burst at most $\sigma$ and sustained rate at most $\rho$. The guarantees of Section~\ref{sec:theoretical_framework} hold uniformly over this set, including an adversary that schedules its traffic inside the envelope to maximize backlog or delay. Section~\ref{sec:results} estimates $(\sigma,\rho)$ from measured traffic with Lemma~\ref{lem:envelope}, which by construction yields parameters that dominate the observed data.

\subsubsection{Empirical Instantiation}
\label{subsubsec:adversary_instantiation}
We instantiate the adversary with four mechanistically distinct attack families, each treated as a separate realization of $A(t)$ with its own $(\sigma,\rho)$: \emph{web-application exploitation} (SQL injection, cross-site scripting and web brute-forcing, interspersed with legitimate traffic and with heterogeneous payloads), \emph{reconnaissance} (port scanning, many short low-payload probes), \emph{volumetric denial of service} (sustained high byte rate) and \emph{credential brute-forcing} (a high-frequency sequence of small, near-uniform attempts). They span a wide range of $(\sigma,\rho)$ and payload distributions.

\subsubsection{Relationship to Crafted Adversarial Evasion}
\label{subsubsec:crafted_evasion}
Much related work considers an adversary that perturbs the feature vector $\mathbf{x}_i$ of individual flows so that $f_\theta(\mathbf{x}_i)$ falls below the threshold~\cite{roshan2024boosting,hu2025tnd,wang2024progen}. Assumption~\ref{ass:adversary} subsumes this class: whatever technique crafts an evasive flow, the flow contributes some payload $b_i$ to $A(t)$, and Theorems~\ref{thm:backlog_bound} and~\ref{thm:delay_bound} apply to the aggregate process whenever it conforms to $\alpha_{\sigma,\rho}$. The framework is therefore \emph{attack-technique-agnostic}: it bounds the aggregate consequence of any perturbation algorithm through its effect on $(\sigma,\rho)$. Section~\ref{sec:proposed_defense} additionally treats a threat specific to the proposed defense, an adversary that manipulates the payload size used to select the threshold (Corollary~\ref{cor:size_gaming}).

\subsection{Detection Service Model}
\label{subsec:detection_service}

Let $D(t)$ be the cumulative bytes of malicious flows \emph{correctly identified} up to time $t$, i.e., flows with $y_i=1 \wedge \hat{y}_i=1$.

\begin{assumption}[Detector service guarantee]
\label{ass:detector}
The detector offers a rate-latency service curve (Definition~\ref{def:rate_latency}) to $A$ with parameters $(R,T)$:
\begin{equation}
\label{eq:detector_constraint}
D(t) \;\geq\; \big(A \otimes \beta_{R,T}\big)(t), \qquad \forall\, t \geq 0.
\end{equation}
\end{assumption}

The guarantee is stated independently of the decision rule that realizes it: $R$ and $T$ are estimated from the correct-detection process of a given detector and threshold policy, and the same formalism covers the static rule~\eqref{eq:decision_rule} and the adaptive rule of Section~\ref{sec:proposed_defense}, which differ only in $(R,T)$.

\subsection{Backlog as a Risk Metric}
\label{subsec:backlog_metric}

The central quantity is the \emph{undetected malicious backlog}
\begin{equation}
\label{eq:backlog_def}
Q(t) \;\triangleq\; A(t) - D(t),
\end{equation}
the cumulative volume of malicious bytes that have arrived but remain unidentified at time $t$. Two modeling choices distinguish it from conventional metrics. First, $Q(t)$ is measured in \emph{bytes}, not flow counts: recall weights every missed flow equally, whereas a security-relevant notion of risk should weight a miss by its potential impact, taken here as proportional to payload size. A missed negligible-payload flow then contributes little to $Q(t)$ and a missed large flow contributes proportionally more, however many other flows are classified correctly (Lemma~\ref{lem:additivity}). Section~\ref{sec:results} shows that recall can stay almost unchanged while $Q(t)$ varies substantially. Second, $Q(t)$ is a \emph{deterministic, worst-case} quantity: Section~\ref{sec:theoretical_framework} bounds it for every $t\ge0$ and every adversary satisfying Assumption~\ref{ass:adversary}, not in expectation or with high probability.

\subsection{Problem Statement}
\label{subsec:problem_statement}

Given Assumptions~\ref{ass:adversary} and~\ref{ass:detector}, Section~\ref{sec:theoretical_framework} answers two questions: (i) under what condition on $(\sigma,\rho,R,T)$ does $Q(t)$ admit a finite deterministic bound, and what is it (Theorem~\ref{thm:backlog_bound})? (ii) Can an adaptive mechanism that varies the threshold with flow byte size provably tighten the delay bound relative to a static baseline, and when does the improvement vanish (Theorem~\ref{thm:delay_bound}, Proposition~\ref{prop:regimes})?

Fig.~\ref{fig:threat_model} summarizes the model as a left-to-right chain of five blocks. In the \emph{adversary} block, the cumulative malicious byte process $A(t)$ (staircase) stays under the leaky-bucket envelope $\alpha_{\sigma,\rho}$ (dashed; intercept $\sigma$, slope $\rho$): in any window of length $\tau$ the increment $\Delta A=A(t{+}\tau)-A(t)$ cannot exceed $\sigma+\rho\tau$. The \emph{flow stream} shows the payload sizes $b_i$ of malicious (orange) and benign (grey) flows together with the feature vector $\mathbf{x}_i\in\mathbb{R}^d$ of one flow. The \emph{detector} maps $\mathbf{x}_i$ to a score $s_i\in[0,1]$ and compares it, on the unit interval, with the size-indexed threshold $\tau(b_i)$ taken from the staircase $\tau_0>\tau_1>\tau_2$; it is characterized only through the \emph{service curve} $\beta_{R,T}$ it offers, and not through its internal decision rule. The \emph{service-curve} block shows $\beta_{R,T}$ with its latency $T$ and rate $R$ against $\alpha$; the vertical distance $v$ and horizontal distance $h$ between the two are the backlog and delay bounds derived in Section~\ref{sec:theoretical_framework}. Together, $A$ and $\beta_{R,T}$ give the correctly identified process $D\ge A\otimes\beta_{R,T}$, and the residual $Q(t)=A(t)-D(t)$ in the last block is the \emph{undetected backlog}, which stays below the dashed level $\sigma+\rho T$ as long as the sustained rate $\rho$ does not exceed $R$ (bars). The strip at the bottom places every configuration on the axis $\rho/R$: up to $\rho/R=1$ the backlog and delay bounds hold for every admissible adversary, beyond it the backlog is unbounded. Estimating $(\sigma,\rho)$ and $(R,T)$ from data (Section~\ref{subsec:envelope_estimation}) therefore turns the diagram into a testable, quantitative statement.

\section{Theoretical Framework}
\label{sec:theoretical_framework}

This section estimates the curve parameters $(\sigma,\rho,R,T)$ from finite measurements while preserving the dominance required by Definitions~\ref{def:arrival_curve}--\ref{def:service_curve} (Section~\ref{subsec:envelope_estimation}), derives a closed-form bound on the undetected backlog (Section~\ref{subsec:backlog_theorem}), shows that it decomposes across flow classes (Section~\ref{subsec:additivity}), derives a complementary delay bound that is strictly sensitive to the service rate (Section~\ref{subsec:delay_theorem}), and classifies every configuration into one of three regimes (Section~\ref{subsec:regimes}).

\begin{figure}[t]
\centering
\includegraphics[width=0.97\columnwidth]{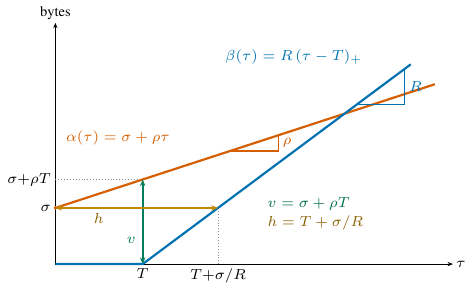}
\caption{Arrival curve $\alpha(\tau)=\sigma+\rho\tau$ and service curve $\beta(\tau)=R(\tau-T)_+$ (schematic, $\rho<R$). The vertical deviation $v=\sigma+\rho T$ is the backlog bound of Theorem~\ref{thm:backlog_bound}; the horizontal deviation $h=T+\sigma/R$ is the delay bound of Theorem~\ref{thm:delay_bound}.}
\label{fig:nc_curves}
\end{figure}

Fig.~\ref{fig:nc_curves} shows the geometry behind the two bounds. The arrival curve $\alpha(\tau)=\sigma+\rho\tau$ starts at the burst $\sigma$ and rises with slope $\rho$; the service curve $\beta(\tau)=R(\tau-T)_+$ is zero until the latency $T$ and then rises with slope $R$. The \emph{vertical} distance $v$ between the curves is the most unprocessed traffic that can be pending at any instant, and it is largest at $\tau=T$, where $\beta$ has not yet started (Theorem~\ref{thm:backlog_bound}). The \emph{horizontal} distance $h$ is the longest time a byte can wait; it is measured where $\alpha$ is highest relative to $\beta$, at $\tau\to0^+$, and equals the time $\beta$ needs to reach the burst $\sigma$ (Theorem~\ref{thm:delay_bound}). Because $R$ enters $h$ through $\sigma/R$ but does not enter $v$, a faster detector shortens the delay bound but leaves the backlog bound unchanged; this contrast drives the design of Section~\ref{sec:proposed_defense}. The figure is schematic and plots no measured data; fitted curves appear in Fig.~\ref{fig:nc_fit}.

\subsection{Estimation of Curve Parameters from Empirical Measurements}
\label{subsec:envelope_estimation}

Assumptions~\ref{ass:adversary}--\ref{ass:detector} require that $\alpha_{\sigma,\rho}$ \emph{dominates} the true malicious arrivals and that $\beta_{R,T}$ is \emph{dominated by} the true detection process. An estimate violating either direction would invalidate the bounds below, and least-squares fitting gives no such guarantee because the fit may fall on the wrong side of individual observations. We therefore estimate both curves as solutions of constrained optimization problems that enforce dominance exactly.

Let $\hat{\alpha}(\tau_k)$ be the maximum malicious byte volume observed in a sliding window of length $\tau_k$, for window lengths $\{\tau_k\}_{k=1}^n$.

\begin{lemma}[Minimal dominating arrival envelope]
\label{lem:envelope}
The pair $(\sigma^\star, \rho^\star)$ solving the linear program
\begin{equation}
\label{eq:lp_alpha}
\min_{\sigma,\rho \geq 0} \; \sigma + \rho \bar{\tau} \quad \textnormal{s.t.} \quad \sigma + \rho\tau_k \;\geq\; \hat{\alpha}(\tau_k), \;\; k=1,\dots,n,
\end{equation}
with $\bar{\tau} = \frac{1}{n}\sum_k \tau_k$, yields a leaky-bucket curve $\alpha_{\sigma^\star,\rho^\star}$ that is not pointwise dominated, on the grid, by any other feasible leaky-bucket curve.
\end{lemma}

\begin{proof}
The constraints are the dominance requirement of Definition~\ref{def:arrival_curve} on $\{\tau_k\}$, so $(\sigma^\star,\rho^\star)$ is feasible. Suppose another feasible $(\sigma,\rho)$ satisfies $\alpha_{\sigma,\rho}(\tau_k) \leq \alpha_{\sigma^\star,\rho^\star}(\tau_k)$ for all $k$, strictly for at least one $k$. Averaging over $k$ gives
\[
\sigma + \rho\bar\tau \;=\; \tfrac{1}{n}\textstyle\sum_k (\sigma+\rho\tau_k) \;<\; \tfrac{1}{n}\textstyle\sum_k (\sigma^\star+\rho^\star\tau_k) \;=\; \sigma^\star+\rho^\star\bar\tau,
\]
which contradicts the optimality of $(\sigma^\star,\rho^\star)$.
\end{proof}

An analogous linear program, with the inequality reversed and the objective maximized, yields the maximal dominated rate-latency curve $\beta_{R^\star,T^\star}$ with $\beta_{R,T}(\tau_k) \leq \hat\beta(\tau_k)$, where $\hat\beta(\tau_k)$ is the observed cumulative correctly detected byte volume over window $\tau_k$. We call this dual procedure \textsc{FitService} and use it for both the static and the adaptive policy.

\begin{remark}
Lemma~\ref{lem:envelope} guarantees dominance only on the grid $\{\tau_k\}$. Section~\ref{sec:results} chooses the grid to span the window lengths at which malicious activity occurs and checks the resulting bound against held-out measurements.
\end{remark}

\subsection{Worst-Case Backlog Bound}
\label{subsec:backlog_theorem}

\begin{theorem}[Deterministic backlog bound]
\label{thm:backlog_bound}
Under Assumptions~\ref{ass:adversary}--\ref{ass:detector}, if $\rho \leq R$, then
\begin{equation}
\label{eq:backlog_bound}
\sup_{t \geq 0} Q(t) \;\leq\; \sigma + \rho T.
\end{equation}
If $\rho > R$, the vertical deviation is infinite and no finite bound of this form exists.
\end{theorem}

\begin{proof}
By Proposition~\ref{prop:classical_backlog}, $Q(t) \leq v(\alpha_{\sigma,\rho}, \beta_{R,T}) = \sup_{\tau \geq 0} [\alpha_{\sigma,\rho}(\tau) - \beta_{R,T}(\tau)]$. For $0<\tau \leq T$, $\beta_{R,T}(\tau) = 0$ and the difference $\sigma + \rho\tau$ is largest at $\tau = T$, giving $\sigma + \rho T$. For $\tau > T$,
\[
\alpha_{\sigma,\rho}(\tau) - \beta_{R,T}(\tau) = \sigma + \rho T + (\rho - R)(\tau - T).
\]
If $\rho \leq R$ the last term is non-positive, so the supremum equals $\sigma + \rho T$. If $\rho > R$ the expression grows without bound as $\tau \to \infty$.
\end{proof}

\begin{corollary}[Zero-latency case]
\label{cor:zero_latency}
If $T = 0$, Theorem~\ref{thm:backlog_bound} reduces to $\sup_t Q(t) \leq \sigma$, independent of $R$.
\end{corollary}

Whenever two policies both have $T=0$ and $\rho \leq R$, Theorem~\ref{thm:backlog_bound} assigns them the \emph{same} worst-case backlog bound regardless of their service rates, since $R$ enters only through the stability condition. The delay bound of Section~\ref{subsec:delay_theorem} does not share this insensitivity.

\subsection{Decomposition Across Flow Classes}
\label{subsec:additivity}

Partition the malicious flows into $m$ disjoint classes $\mathcal{C}_1,\dots,\mathcal{C}_m$, for instance by payload size, and let $A_j(t)$ and $D_j(t)$ be the arrival and correct-detection byte processes of class $\mathcal{C}_j$, so that $A=\sum_j A_j$ and $D=\sum_j D_j$.

\begin{lemma}[Additivity of backlog across flow classes]
\label{lem:additivity}
$Q(t) = \sum_{j=1}^m Q_j(t)$, where $Q_j(t) \triangleq A_j(t) - D_j(t)$. If $A_j(t) \equiv 0$, then $Q_j(t) \equiv 0$, so $\mathcal{C}_j$ contributes nothing to $Q(t)$ irrespective of the detector's behavior on it.
\end{lemma}

\begin{proof}
$Q = A - D = \sum_j (A_j - D_j) = \sum_j Q_j$. If $A_j \equiv 0$ then $0 \leq D_j \leq A_j = 0$, so $D_j \equiv 0$ and $Q_j \equiv 0$.
\end{proof}

\begin{corollary}
\label{cor:zero_byte_class}
A class of malicious flows carrying zero payload contributes zero to the backlog bound of Theorem~\ref{thm:backlog_bound}, whatever the detector's recall on that class.
\end{corollary}

Corollary~\ref{cor:zero_byte_class} turns the byte-weighting rationale of Section~\ref{subsec:backlog_metric} into a mathematical consequence: flow-count failures on negligible-payload traffic are immaterial to $Q(t)$, and the bound is carried by the payload-bearing classes.

\subsection{Worst-Case Delay Bound and Sensitivity to the Service Rate}
\label{subsec:delay_theorem}

\begin{theorem}[Deterministic delay bound]
\label{thm:delay_bound}
Under Assumptions~\ref{ass:adversary}--\ref{ass:detector}, if $\rho \leq R$, the worst-case detection delay satisfies
\begin{equation}
\label{eq:delay_bound}
D_{\max} \;\triangleq\; \sup_{t\geq 0} d(t) \;\leq\; T + \frac{\sigma}{R}.
\end{equation}
\end{theorem}

\begin{proof}
By Proposition~\ref{prop:classical_delay}, $D_{\max} \leq h(\alpha_{\sigma,\rho},\beta_{R,T})$. Setting $\alpha_{\sigma,\rho}(\tau) = \beta_{R,T}(\tau+d)$ gives $\sigma + \rho\tau = R(\tau + d - T)$, hence
\[
d(\tau) = T + \frac{\sigma}{R} - \tau\Big(1 - \frac{\rho}{R}\Big).
\]
Since $\rho \leq R$, $d(\tau)$ is non-increasing in $\tau$, so its supremum is the limit $\tau \to 0^+$, namely $T + \sigma/R$.
\end{proof}

\begin{corollary}[Strict monotonicity in the service rate]
\label{cor:monotonicity}
For fixed $(\sigma,T)$ with $\sigma>0$, $D_{\max}$ is a strictly decreasing function of $R$:
\begin{equation}
\label{eq:monotonicity}
\frac{\partial D_{\max}}{\partial R} = -\frac{\sigma}{R^2} \;<\; 0, \qquad R > 0.
\end{equation}
\end{corollary}

Corollary~\ref{cor:monotonicity} is the basis on which an adaptive policy provably improves on a static one: if it offers $\beta_{R_{\mathrm{ad}},T}$ with $R_{\mathrm{ad}} > R_{\mathrm{st}}$ against the same $\alpha_{\sigma,\rho}$, then
\begin{equation}
\label{eq:adaptive_improvement}
D_{\max}^{\mathrm{ad}} \;<\; D_{\max}^{\mathrm{st}} \qquad \textnormal{whenever} \qquad R_{\mathrm{ad}} > R_{\mathrm{st}},
\end{equation}
however small the difference $R_{\mathrm{ad}} - R_{\mathrm{st}}$. This fixes the \emph{direction} of the improvement analytically; Section~\ref{sec:results} reports its magnitude.

\subsection{Regime Classification}
\label{subsec:regimes}

Theorems~\ref{thm:backlog_bound} and~\ref{thm:delay_bound} partition every calibrated configuration into three mutually exclusive regimes.

\begin{proposition}[Regime classification]
\label{prop:regimes}
Let $(\sigma,\rho,R_{\mathrm{st}},T)$ and $(\sigma,\rho,R_{\mathrm{ad}},T)$ be the calibrated parameters of a static and an adaptive policy under a common adversary, with $R_{\mathrm{ad}} \geq R_{\mathrm{st}}$ (guaranteed for the proposed mechanism by Lemma~\ref{lem:threshold_monotonicity}). Exactly one of the following holds:
\begin{enumerate}
\item[(i)] \textbf{Stable-differentiating}: $\rho \leq R_{\mathrm{st}} < R_{\mathrm{ad}}$. Both bounds are finite and, by Corollary~\ref{cor:monotonicity}, $D_{\max}^{\mathrm{ad}} < D_{\max}^{\mathrm{st}}$ strictly.
\item[(ii)] \textbf{Stable-saturated}: $\rho \leq R_{\mathrm{st}} = R_{\mathrm{ad}}$. Both bounds are finite and identical, as the adaptive mechanism does not change the service rate.
\item[(iii)] \textbf{Unstable}: $\rho > R_{\mathrm{st}}$. By Theorem~\ref{thm:backlog_bound} no finite deterministic bound exists for the static policy, and none exists for the adaptive policy either if $\rho > R_{\mathrm{ad}}$.
\end{enumerate}
\end{proposition}

The proposition does not say which regime a given attack occupies; that is empirical (Section~\ref{sec:results}). Its role is to establish before any calibration that regime~(iii) is a genuine mathematical possibility under Assumptions~\ref{ass:adversary}--\ref{ass:detector}, so that its occurrence signals a violated stability condition and not a failure of the estimation procedure of Lemma~\ref{lem:envelope}.

\section{Proposed Adaptive Defense}
\label{sec:proposed_defense}

This section introduces an adaptive detection policy motivated by Section~\ref{sec:theoretical_framework}. Section~\ref{subsec:design_principles} establishes a monotonicity property of the service rate $R$ in the decision threshold, which grounds the design in the formalism rather than treating thresholds as free hyperparameters. Section~\ref{subsec:threshold_function} defines the adaptive threshold, Section~\ref{subsec:algorithm} states the procedure, and Section~\ref{subsec:theory_connection} states which guarantees the policy does and does not provide.

\begin{figure*}[!t]
\centering
\includegraphics[width=\textwidth]{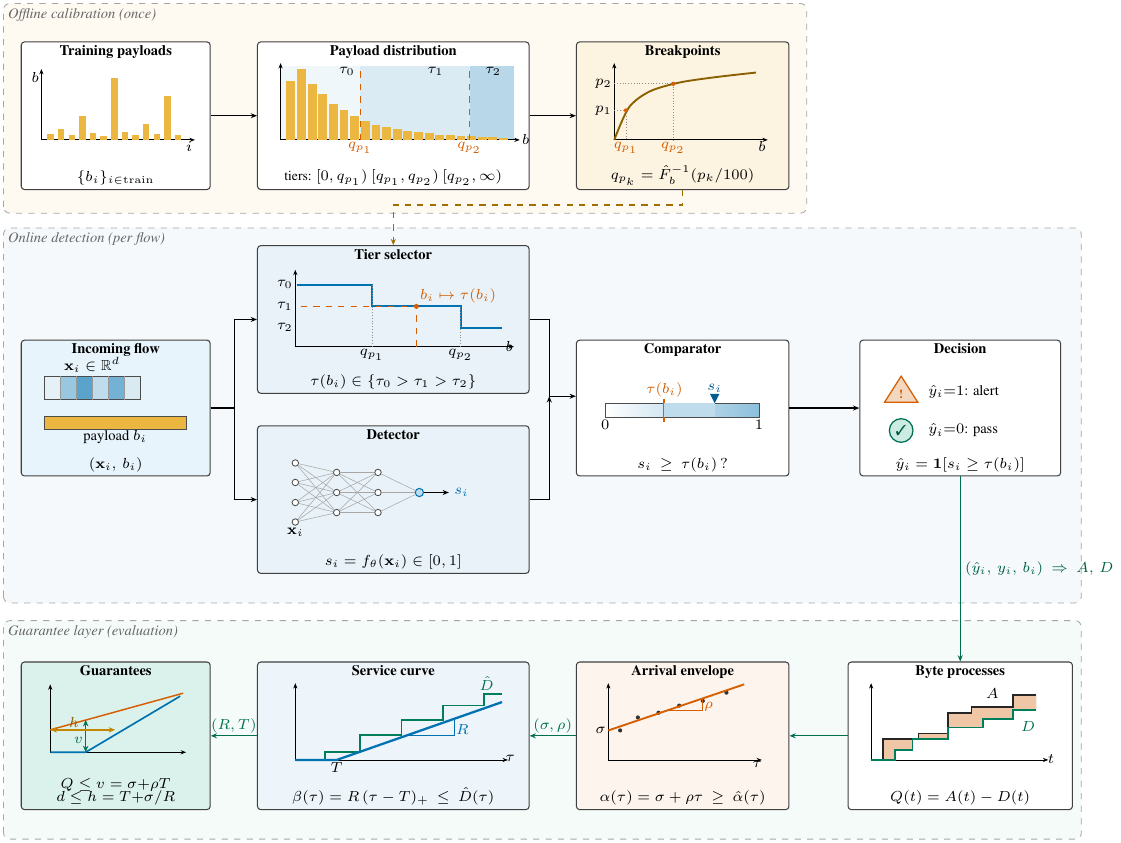}
\caption{Adaptive detection pipeline. Offline (once), the breakpoints $q_{p_1},q_{p_2}$ are read from the distribution of training payload sizes. Online (per flow), the score $s_i=f_\theta(\mathbf{x}_i)$ is compared with the tier threshold $\tau(b_i)$ selected from the payload size $b_i$. The guarantee layer fits $\alpha_{\sigma,\rho}$ and $\beta_{R,T}$ to the resulting processes and evaluates the bounds $v$ and $h$.}
\label{fig:defense_architecture}
\end{figure*}

\subsection{Design Principles}
\label{subsec:design_principles}

The rule of Eq.~\eqref{eq:decision_rule} flags flow $i$ if and only if $f_\theta(\mathbf{x}_i) \geq \tau$. The following property, immediate from this definition, relates $R$ to the threshold. It is stated for thresholds that may differ from flow to flow, so that it covers both the uniform case and the adaptive policy defined below.

\begin{lemma}[Monotonicity of the detection service rate in the threshold]
\label{lem:threshold_monotonicity}
For a fixed detector $f_\theta$, let $D(t;\tau)$ be the cumulative correctly detected malicious byte process under a static threshold $\tau$, and $D(t;\tau')$ the one under a flow-dependent assignment $\tau'=(\tau'_i)_i$. If $\tau'_i \leq \tau$ for every flow $i$, then $D(t;\tau') \geq D(t;\tau)$ for all $t \geq 0$, and consequently any rate-latency service curve satisfied under $\tau$ is also satisfied under $\tau'$: $R(\tau') \geq R(\tau)$.
\end{lemma}

\begin{proof}
For every flow $i$ with $y_i = 1$, $\mathbf{1}[f_\theta(\mathbf{x}_i) \geq \tau] \leq \mathbf{1}[f_\theta(\mathbf{x}_i) \geq \tau'_i]$, since $\tau'_i \leq \tau$: the malicious flows flagged at $\tau$ are also flagged at $\tau'_i$. Summing the byte contributions of the correctly flagged malicious flows over this pointwise-dominating indicator gives $D(t;\tau') \geq D(t;\tau)$. Since $R(\tau)$ is estimated by \textsc{FitService} (Section~\ref{subsec:envelope_estimation}) as the maximal rate dominated by $D(\cdot;\tau)$, and $D(\cdot;\tau') \geq D(\cdot;\tau)$ pointwise, the maximal dominated rate satisfies $R(\tau') \geq R(\tau)$.
\end{proof}

Lowering $\tau$ uniformly therefore cannot reduce, and in general increases, the service rate, which provides a route to the premise $R_{\mathrm{ad}} > R_{\mathrm{st}}$ of Corollary~\ref{cor:monotonicity}. A uniform reduction, however, treats all flows alike and so does not exploit Lemma~\ref{lem:additivity}: flows that contribute little to $Q(t)$ pay the same precision cost as those that carry most of the byte-weighted backlog. This motivates a threshold that varies with the payload size $b_i$, lowered preferentially for the payload-bearing classes that carry the bound (Corollary~\ref{cor:zero_byte_class}) and left unchanged for low-payload flows.

\subsection{Adaptive Byte-Weighted Threshold Function}
\label{subsec:threshold_function}

Let $q_{p}$ be the $p$-th percentile of the payload sizes $\{b_i\}$ of the training partition, so that $q_p$ is computed independently of the evaluation data.

\begin{definition}[Adaptive byte-weighted threshold]
\label{def:adaptive_threshold}
For percentile breakpoints $p_1 < p_2 \in (0,100)$ and threshold levels $\tau_0 > \tau_1 > \tau_2 \in [0,1]$,
\begin{equation}
\label{eq:adaptive_threshold}
\tau(b) \;=\;
\begin{cases}
\tau_2, & b \geq q_{p_2}, \\[2pt]
\tau_1, & q_{p_1} \leq b < q_{p_2}, \\[2pt]
\tau_0, & b < q_{p_1},
\end{cases}
\end{equation}
and the adaptive decision rule replaces Eq.~\eqref{eq:decision_rule} by
\begin{equation}
\label{eq:adaptive_decision_rule}
\hat{y}_i \;=\; \mathbf{1}\big[ f_\theta(\mathbf{x}_i) \geq \tau(b_i) \big].
\end{equation}
\end{definition}

The threshold is non-increasing in $b$: flows below the $p_1$-th percentile are judged at the baseline $\tau_0$, whereas flows above the $p_2$-th percentile, the class that dominates the byte-weighted backlog in Section~\ref{sec:results}, are judged at the lowest and hence most sensitive level $\tau_2$, at which a low detector score suffices to flag a flow. Section~\ref{sec:results} uses $p_1=50$, $p_2=90$ and $(\tau_0,\tau_1,\tau_2) = (0.40, 0.35, 0.25)$. Choosing $\tau_0 = 0.40$ rather than the nominal static $\tau=0.50$ applies the uniform reduction of Lemma~\ref{lem:threshold_monotonicity} to the baseline tier of an otherwise size-graded policy. The policy depends on $f_\theta$ only through its scalar output in $[0,1]$, so it applies unchanged to any probabilistic classifier.

\begin{corollary}[Robustness to size-gaming adversaries]
\label{cor:size_gaming}
Let the static threshold be $\tau$ with $\tau_0 \leq \tau$ (here $\tau_0=0.40<0.50=\tau$). Suppose an adversary manipulates, by traffic shaping, fragmentation or padding suppression, the payload sizes $b_i$ observed by the detector, in any way whatsoever. Then the induced service rate satisfies $R_{\mathrm{ad}}^{\mathrm{gamed}} \geq R_{\mathrm{st}}$. The least favorable manipulation, which forces $b_i<q_{p_1}$ for every flow, yields the uniform threshold $\tau_0$.
\end{corollary}

\begin{proof}
Whatever sizes are observed, Eq.~\eqref{eq:adaptive_threshold} assigns each flow a threshold $\tau(b_i) \in \{\tau_0,\tau_1,\tau_2\}$ with $\tau(b_i) \leq \tau_0 \leq \tau$. Lemma~\ref{lem:threshold_monotonicity} with $\tau'_i=\tau(b_i)$ gives $R_{\mathrm{ad}}^{\mathrm{gamed}} \geq R_{\mathrm{st}}$. Among all manipulations, the assignment $\tau'_i=\tau_0$ for every $i$ is pointwise the largest, so it yields the smallest service rate.
\end{proof}

Even the least sensitive tier of the policy lies below the static threshold, so such an adversary can at best suppress the \emph{additional} improvement of the tiers $\tau_1,\tau_2$ (Corollary~\ref{cor:monotonicity}); it cannot make the policy underperform the static baseline.

\subsection{Detection Procedure}
\label{subsec:algorithm}

Fig.~\ref{fig:defense_architecture} shows the detection pipeline and Algorithm~\ref{alg:adaptive_detection} states the procedure. The pipeline has three zones. In the \emph{offline calibration} zone, performed once, the training payload sizes $\{b_i\}_{\mathrm{train}}$ are summarized by their heavy-tailed distribution, and the breakpoints are read from its empirical distribution function as $q_{p_k}=F_b^{-1}(p_k/100)$; the two cut points divide the payload axis into the three tiers $\tau_0,\tau_1,\tau_2$. In the \emph{online detection} zone, each incoming flow is split into two independent branches: the feature vector $\mathbf{x}_i$ (header cells) is scored by the detector, giving $s_i=f_\theta(\mathbf{x}_i)$, while the payload size $b_i$ (orange bar) is looked up on the staircase of Eq.~\eqref{eq:adaptive_threshold} to give $\tau(b_i)$. The comparator places $s_i$ and $\tau(b_i)$ on the unit interval and outputs $\hat y_i=\mathbf{1}[s_i\ge\tau(b_i)]$, which raises an alert ($\hat y_i{=}1$) or lets the flow pass ($\hat y_i{=}0$). Because the branches are independent, the tier lookup adds no dependence on the detector internals. In the \emph{guarantee layer}, the decisions together with the labels and payloads available at evaluation time yield the processes $A(t)$ and $D(t)$; the dominating envelope $\alpha_{\sigma,\rho}\ge\hat\alpha$ and the dominated service curve $\beta_{R,T}\le\hat D$ are then fitted as in Section~\ref{subsec:envelope_estimation}, and the vertical and horizontal distances between them give the bounds $v=\sigma+\rho T$ and $h=T+\sigma/R$. This layer runs outside the per-flow path and does not affect detection latency.

\begin{algorithm}[t]
\caption{Adaptive Byte-Weighted Detection}
\label{alg:adaptive_detection}
\scriptsize
\begin{algorithmic}[1]
\REQUIRE Trained detector $f_\theta : \mathbb{R}^d \to [0,1]$; training payload sizes $\{b_i\}_{i\in\mathrm{train}}$; percentiles $p_1 < p_2$; thresholds $\tau_0 > \tau_1 > \tau_2 \in [0,1]$; flow stream $\{(\mathbf{x}_i, b_i)\}$
\ENSURE Decision $\hat{y}_i \in \{0,1\}$ for each incoming flow $i$
\STATE \textit{Phase 1 -- Offline calibration (once, before deployment):}
\STATE \hspace{1em} $q_{p_1} \gets \mathrm{percentile}(\{b_i\}_{i\in\mathrm{train}}, p_1)$;\quad $q_{p_2} \gets \mathrm{percentile}(\{b_i\}_{i\in\mathrm{train}}, p_2)$
\STATE \textit{Phase 2 -- Online detection (for each incoming flow):}
\FOR{each incoming flow $i$ with $\mathbf{x}_i$ and $b_i$}
    \STATE $s_i \gets f_\theta(\mathbf{x}_i)$ \COMMENT{scalar score, Section~\ref{subsec:system_model}}
    \IF{$b_i \geq q_{p_2}$}
        \STATE $\tau(b_i) \gets \tau_2$ \COMMENT{high-payload tier}
    \ELSIF{$b_i \geq q_{p_1}$}
        \STATE $\tau(b_i) \gets \tau_1$ \COMMENT{intermediate-payload tier}
    \ELSE
        \STATE $\tau(b_i) \gets \tau_0$ \COMMENT{baseline tier}
    \ENDIF
    \STATE $\hat{y}_i \gets \mathbf{1}[s_i \geq \tau(b_i)]$ \COMMENT{Eq.~\eqref{eq:adaptive_decision_rule}}
    \STATE \textbf{output} $\hat{y}_i$
\ENDFOR
\end{algorithmic}
\end{algorithm}

Beyond the static rule, the per-flow cost is a comparison of $b_i$ with two precomputed scalars; Phase~1 runs once per deployment. Section~\ref{sec:results} reports the measured overhead on edge hardware.

\subsection{Relationship to the Theoretical Guarantees}
\label{subsec:theory_connection}

The design targets the premise of Corollary~\ref{cor:monotonicity}: Section~\ref{sec:results} estimates $(R_{\mathrm{st}}, R_{\mathrm{ad}})$ with \textsc{FitService} and reports, per scenario, whether $R_{\mathrm{ad}} > R_{\mathrm{st}}$ and, where it does, the reduction in the delay bound of Theorem~\ref{thm:delay_bound}. Two limitations are stated explicitly. First, by Corollary~\ref{cor:zero_latency}, when both policies have $T=0$ the \emph{backlog} bound is unaffected by the improvement in $R$: the guaranteed advantage lies in the delay bound, and any reduction in \emph{typical-case} backlog seen in Section~\ref{sec:results} is a property of the measured traffic, not a consequence of Theorem~\ref{thm:backlog_bound} for arbitrary adversaries. Second, Lemma~\ref{lem:threshold_monotonicity} guarantees only $R_{\mathrm{ad}} \geq R_{\mathrm{st}}$; equality occurs in the stable-saturated regime of Proposition~\ref{prop:regimes}(ii), where the baseline detector already operates at a service rate that the adaptive policy cannot raise.

\section{Experimental Setup}
\label{sec:experimental_setup}

\begin{figure}[t]
\centering
\includegraphics[width=0.97\columnwidth]{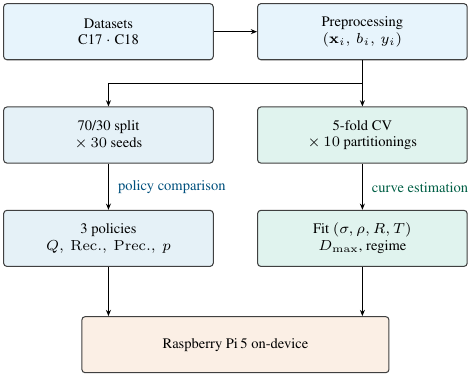}
\caption{Experimental workflow. C17 and C18 denote CICIDS2017 and CSE-CIC-IDS2018. The policy-comparison branch (30 stratified seeds) and the curve-estimation branch (5-fold cross-validation, 10 partitionings) both feed the on-device evaluation.}
\label{fig:methodology_pipeline}
\end{figure}

This section describes the datasets, detectors, policy instantiation, curve-estimation protocol, statistical methodology and edge platform. Fig.~\ref{fig:methodology_pipeline} gives the overall workflow: after preprocessing, the data feed two parallel branches, a 30-seed train/test protocol that compares the detection policies (Section~\ref{subsec:evaluation_protocol}) and a cross-validated, pooled protocol that fits $(\sigma,\rho,R,T)$ and the resulting bounds (Section~\ref{subsec:curve_estimation}); both branches converge in the on-device re-evaluation on the Raspberry Pi~5 (Section~\ref{subsec:edge_platform}). The figure plots no numerical result.

\subsection{Datasets, Attack Scenarios and Preprocessing}
\label{subsec:datasets}
\label{subsec:preprocessing}

Experiments use two independently collected public datasets, CICIDS2017 and CSE-CIC-IDS2018, both generated with CICFlowMeter and distributed as flow-level features. Two datasets test whether the results generalize across capture environments. From CICIDS2017 we evaluate WebAttack (brute-force, cross-site scripting and SQL injection), PortScan, DDoS and BruteForce (FTP- and SSH-Patator); from CSE-CIC-IDS2018 the corresponding WebAttack, DDoS and BruteForce scenarios, adapted to that dataset's column names. Each scenario is evaluated as a separate binary detection problem, and the four families differ in the quantities that matter for the framework: PortScan consists of many low-payload probes, DDoS of a sustained high byte rate, BruteForce of small near-uniform attempts and WebAttack of heterogeneous payloads interspersed with legitimate traffic. Table~\ref{tab:master} summarizes flow counts and class balance.

Each flow is represented by the numeric CICFlowMeter features (excluding identifier and label columns), giving $\mathbf{x}_i \in \mathbb{R}^d$. The payload size $b_i$ is the sum of the forward and backward total payload-length fields, so that a flow with no payload has $b_i=0$ and contributes nothing to the byte-weighted backlog, in line with the zero-byte class of Corollary~\ref{cor:zero_byte_class}. Records with infinite or missing values, which arise from divisions by zero on zero-duration flows, are removed. The label $y_i$ is $1$ for every flow not labeled benign, irrespective of attack sub-category.

\subsection{Detectors and Adaptive Policy Instantiation}
\label{subsec:architectures}
\label{subsec:policy_instantiation}

The primary detector $f_\theta$ is a random forest (100 trees, maximum depth 10)~\cite{breiman2001random}, chosen for the edge deployment because tree-ensemble inference is generally lightweight; this study benchmarks the random forest only (Section~\ref{subsec:edge_results}), so the latency and throughput figures show that \emph{this} detector is viable on the target hardware, not that it is optimal among the architectures below. To test whether the results are specific to it, three further families are evaluated under an identical protocol: logistic regression (standardized features), gradient boosting (100 estimators, depth 3) and a multilayer perceptron (hidden layers of 32 and 16 units). All four output a scalar in $[0,1]$ and are compatible with Definition~\ref{def:adaptive_threshold}.

Definition~\ref{def:adaptive_threshold} is instantiated with $p_1=50$, $p_2=90$ and $(\tau_0,\tau_1,\tau_2) = (0.40, 0.35, 0.25)$. The breakpoints split flows into the lower half of payload sizes, the next $40\%$ and the largest $10\%$, the class that carries most of the byte-weighted backlog, which receives the lowest threshold. The baseline level $\tau_0=0.40$ coincides with the threshold of the uniformly lowered baseline of Section~\ref{subsec:evaluation_protocol}, so that comparing the two policies isolates the contribution of the size-dependent tiers beyond uniform lowering. For every train/test partition, $q_{50}$ and $q_{90}$ are computed from the training payloads only and applied unchanged to the held-out partition, so no test information enters the calibration.

\subsection{Curve Parameter Estimation Protocol}
\label{subsec:curve_estimation}

$(\sigma,\rho,R,T)$ are estimated with \textsc{FitService} and its dual (Lemma~\ref{lem:envelope}) on a grid of window lengths $\{\tau_k\}$, restricted to the large-payload class (flows above the median payload), which carries most of the backlog (Corollary~\ref{cor:zero_byte_class}). Because this class is a minority of attack traffic in every scenario, reliable estimation needs more samples than a single held-out partition provides. The arrival parameters $(\sigma,\rho)$ depend only on labels and payload sizes, not on a detector, and are estimated by pooling the whole dataset. The service parameters $(R,T)$ additionally need a prediction for every pooled flow; these come from five-fold stratified cross-validation, so that every flow receives an out-of-fold prediction and none contributes to both training and scoring. The estimation is repeated over ten independent fold assignments to characterize its sampling variation.

\subsection{Evaluation Protocol and Statistical Testing}
\label{subsec:evaluation_protocol}

Policies are evaluated on stratified 70\%/30\% train/test partitions repeated over $30$ seeds per scenario for the primary comparison and over $10$ seeds for the multi-architecture comparison (Section~\ref{subsec:multimodel}). On each partition, the static policy (Eq.~\eqref{eq:decision_rule}, $\tau=0.5$), a uniformly lowered baseline ($\tau=0.4$) and the adaptive policy are evaluated on the identical held-out data and detector instance. Besides the backlog $Q(t)$ of Eq.~\eqref{eq:backlog_def}, we report the flow-count metrics
\begin{align}
\mathrm{Recall} &= \frac{|\{i : \hat y_i = 1 \wedge y_i = 1\}|}{|\{i : y_i = 1\}|}, \label{eq:precision_recall_a}\\
\mathrm{Precision} &= \frac{|\{i : \hat y_i = 1 \wedge y_i = 1\}|}{|\{i : \hat y_i = 1\}|}. \label{eq:precision_recall}
\end{align}
Reporting both lets Section~\ref{sec:results} show where the byte-weighted and flow-count views diverge. Significance of paired differences in $Q(t)$ across seeds is assessed with the Wilcoxon signed-rank test, preferred over a paired $t$-test because the backlog distributions are heavy-tailed, as expected when a few high-payload classes dominate $Q(t)$ (Lemma~\ref{lem:additivity}).

\subsection{Edge Deployment Platform}
\label{subsec:edge_platform}

The random forest and adaptive policy are also deployed on a Raspberry Pi~5 (Model B), a single-board computer representative of edge monitoring hardware used for lightweight detection~\cite{keskin2026reliability,panopio2026deployable}. We report single-flow latency, measured by timing sequential predictions at steady state after a warm-up, and amortized throughput, measured by timing batched inference over the test partition. Temperature is read from the thermal zone, and measurement is deferred whenever it exceeds $65^\circ\mathrm{C}$ to exclude thermal throttling. Section~\ref{sec:results} also recomputes $(\sigma,\rho,R,T)$ on-device with the measured service rate as a direct check of the guarantees. Comparing the on-device results with those of the workstation tests whether the advantage of the adaptive policy depends on workstation-class resources, and reporting latency and throughput separately distinguishes the response time to a single flow from the capacity to keep up with a sustained stream.

\section{Results}
\label{sec:results}

This section evaluates the defense of Section~\ref{sec:proposed_defense} and the guarantees of Section~\ref{sec:theoretical_framework} under the protocol of Section~\ref{sec:experimental_setup}: the policy comparison and ablation on CICIDS2017 (Section~\ref{subsec:main_comparison}), generalization to CSE-CIC-IDS2018 (Section~\ref{subsec:cross_dataset}) and across detector architectures (Section~\ref{subsec:multimodel}), validation of Theorems~\ref{thm:backlog_bound} and~\ref{thm:delay_bound} against the fitted curves (Section~\ref{subsec:theorem_validation}), the edge deployment (Section~\ref{subsec:edge_results}), the hardware-grounded stability check (Section~\ref{subsec:corollary_validation}) and six crafted evasion attacks (Section~\ref{subsec:adversarial_eval}).

\subsection{Main Policy Comparison}
\label{subsec:main_comparison}

Table~\ref{tab:master} consolidates all seven scenarios. For the static ($\tau=0.5$), uniformly lowered ($\tau=0.4$) and adaptive policies it reports the median backlog $Q$ (Eq.~\eqref{eq:backlog_def}), recall and precision (Eq.~\eqref{eq:precision_recall}) over $30$ random partitions, the Wilcoxon $p$-values, and the fitted curve parameters and regime of Section~\ref{subsec:theorem_validation}. This subsection discusses the CICIDS2017 block and Section~\ref{subsec:cross_dataset} the CSE-CIC-IDS2018 block.

\begin{table*}[t]
\centering
\caption{Policy comparison across all seven attack scenarios (median over 30 seeds; C17 = CICIDS2017, C18 = CSE-CIC-IDS2018). Static: $\tau=0.5$; Global: uniformly lowered, $\tau=0.4$; Adaptive: Definition~\ref{def:adaptive_threshold}. $\Delta Q$: change in median backlog relative to the static policy. $p_{\mathrm{st}}$, $p_{\mathrm{gl}}$: Wilcoxon signed-rank $p$-values, adaptive vs.\ static and vs.\ global. $\sigma,\rho,R$ and the regime (Proposition~\ref{prop:regimes}) are the fitted curve parameters of Table~\ref{tab:curve_params}; $R$ is reported for the static and adaptive policies only.}
\label{tab:master}
\scriptsize
\setlength{\tabcolsep}{2.4pt}
\renewcommand{\arraystretch}{0.93}
\begin{tabular}{llrrlrrrrrrlrrr}
\toprule
Data & Scenario & Flows & Atk.\,\% & Policy & $Q$ (B) & $\Delta Q$ (\%) & Recall & Prec. & $p_{\mathrm{st}}$ & $p_{\mathrm{gl}}$ & Regime & $\sigma$ (B) & $\rho$ (B/s) & $R$ (B/s) \\
\midrule
C17 & WebAttack & 170{,}231 & 1.28 & Static & 122{,}139.5 & -- & 0.9740 & 1.0000 & -- & -- & stable-diff. & 2{,}597{,}932.7 & 57{,}754.3 & 83{,}086--85{,}021 \\
 &  &  &  & Global & 65{,}855.5 & $-46.1$ & 0.9794 & 0.9984 & -- & -- &  &  &  & -- \\
 &  &  &  & Adaptive & 37{,}979.0 & $-68.9$ & 0.9809 & 0.9977 & $<\!10^{-4}$ & $<\!10^{-4}$ &  &  &  & 84{,}849 \\
\cmidrule(lr){1-15}
C17 & PortScan & 286{,}096 & 55.51 & Static & 8{,}098.5 & -- & 0.9999 & 1.0000 & -- & -- & stable-sat. & 23{,}269.7 & 3{,}263.9 & 3{,}496.6 \\
 &  &  &  & Global & 4{,}243.5 & $-47.6$ & 0.9999 & 1.0000 & -- & -- &  &  &  & -- \\
 &  &  &  & Adaptive & 2{,}986.0 & $-63.1$ & 0.9999 & 1.0000 & 0.0003 & 0.0022 &  &  &  & 3{,}496.6 \\
\cmidrule(lr){1-15}
C17 & DDoS & 225{,}711 & 56.72 & Static & 198.0 & -- & 0.9996 & 1.0000 & -- & -- & stable-sat. & 138.0 & 11{,}657.7 & 11{,}659.1 \\
 &  &  &  & Global & 147.0 & $-25.8$ & 0.9997 & 0.9999 & -- & -- &  &  &  & -- \\
 &  &  &  & Adaptive & 147.0 & $-25.8$ & 0.9997 & 0.9999 & $<\!10^{-4}$ & undef. &  &  &  & 11{,}659.1 \\
\cmidrule(lr){1-15}
C17 & BruteForce & 445{,}909 & 3.10 & Static & 44.0 & -- & 0.9983 & 1.0000 & -- & -- & stable-sat. & 28{,}037.3 & 4{,}804.0 & 5{,}084.4 \\
 &  &  &  & Global & 0.0 & $-100.0$ & 0.9995 & 1.0000 & -- & -- &  &  &  & -- \\
 &  &  &  & Adaptive & 0.0 & $-100.0$ & 0.9995 & 0.9998 & 0.0010 & 0.083 &  &  &  & 5{,}084.4 \\
\midrule
C18 & WebAttack & 1{,}042{,}956 & 0.03 & Static & 56{,}962.0 & -- & 0.5872 & 1.0000 & -- & -- & unstable & 744{,}910.0 & 820.7 & 783.83$^{\dagger}$ \\
 &  &  &  & Global & 10{,}041.5 & $-82.4$ & 0.6743 & 1.0000 & -- & -- &  &  &  & -- \\
 &  &  &  & Adaptive & 5{,}802.0 & $-89.8$ & 0.6743 & 1.0000 & $4\times10^{-5}$ & 0.0014 &  &  &  & -- \\
\cmidrule(lr){1-15}
C18 & DDoS & 1{,}048{,}575 & 65.59 & Static & 0.0 & -- & $\approx$1 & $\approx$1 & -- & -- & -- & -- & -- & -- \\
 &  &  &  & Global & 0.0 & -- & $\approx$1 & $\approx$1 & -- & -- &  &  &  & -- \\
 &  &  &  & Adaptive & 0.0 & -- & $\approx$1 & $\approx$1 & -- & -- &  &  &  & -- \\
\cmidrule(lr){1-15}
C18 & BruteForce & 1{,}048{,}575 & 36.33 & Static & 0.0 & -- & $\approx$1 & $\approx$1 & -- & -- & -- & -- & -- & -- \\
 &  &  &  & Global & 0.0 & -- & $\approx$1 & $\approx$1 & -- & -- &  &  &  & -- \\
 &  &  &  & Adaptive & 0.0 & -- & $\approx$1 & $\approx$1 & -- & -- &  &  &  & -- \\
\bottomrule
\end{tabular}
\par\vspace{2pt}
{\footnotesize\noindent $^{\dagger}$On-device estimate from real wall-clock timestamps (Section~\ref{subsec:corollary_validation}); not separated by policy. ``--'': not applicable or not computed. For C18 DDoS and BruteForce the static backlog is zero, so $\Delta Q$ is undefined; recall and precision are $\approx$1, the policies are indistinguishable, and curve parameters were not fitted. undef.: test undefined (identical values on every seed).}
\end{table*}

On CICIDS2017 the adaptive policy never exceeds the backlog of either baseline. It achieves a strict reduction on WebAttack and PortScan and exactly matches the uniformly lowered baseline on DDoS and BruteForce. It is significantly better than the static baseline in every scenario ($p_{\mathrm{st}}$ column). Against the uniformly lowered baseline the improvement is significant on WebAttack and PortScan, indistinguishable on BruteForce ($p=0.083$) and undefined on DDoS, where the two policies coincide on every seed. This is consistent with Lemma~\ref{lem:threshold_monotonicity}: the size-dependent component helps beyond uniform lowering where the detector's misses are concentrated in a payload-skewed subset of traffic (WebAttack, PortScan), and adds nothing where uniform lowering already reaches the detector's maximum service rate (DDoS, BruteForce). The gain is not free: precision falls slightly on WebAttack ($1.0000\rightarrow0.9977$) and BruteForce ($1.0000\rightarrow0.9998$), the worst case being $0.23$ percentage points.

\subsubsection{Ablation: Contribution of Each Mechanism Component}
\label{subsubsec:ablation}
\begin{figure}[t]
\centering
\includegraphics[width=\columnwidth]{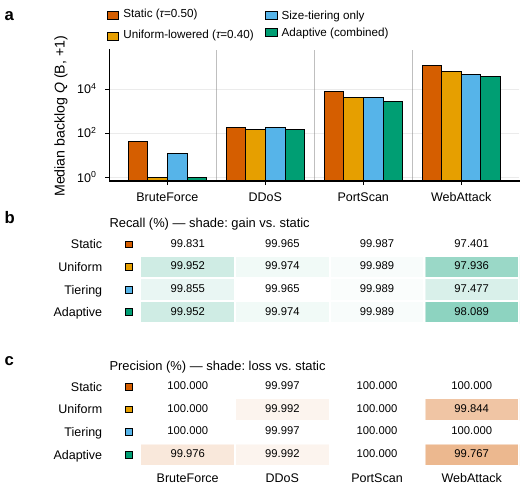}
\caption{Ablation across the four CICIDS2017 scenarios (30 seeds). (a) Median backlog (log scale). (b) Recall and (c) precision, in percent; cell shading shows the gain in recall and the loss in precision relative to the static policy. Size tiering alone equals the static policy on DDoS and trails uniform lowering on BruteForce, whereas the combined policy matches or exceeds both components in every scenario.}
\label{fig:ablation}
\end{figure}

The adaptive policy combines a uniform reduction of the baseline threshold ($\tau_0=0.40$ instead of $0.50$) and a size-dependent tiering above it ($\tau_1,\tau_2$ for flows above the training median and 90th percentile). To isolate their contributions, Fig.~\ref{fig:ablation} adds a \emph{size-tiering only} configuration that keeps the tiers of Eq.~\eqref{eq:adaptive_threshold} but sets $\tau_0=0.50$.

The ablation shows what Table~\ref{tab:master} hides. On DDoS the size-tiering-only configuration equals the static baseline (median backlog $198.0$), and on BruteForce it improves the static value ($44.0$) only to $12.0$, against $0.0$ for uniform lowering. For these two attacks essentially all of the combined policy's improvement therefore comes from the uniform reduction, consistent with the stable-saturated classification of Proposition~\ref{prop:regimes}(ii). On WebAttack, tiering alone outperforms uniform lowering ($49{,}157.5$ versus $65{,}855.5$ bytes), so the size-dependent component gives an improvement \emph{beyond} what uniform lowering achieves; on PortScan the two are nearly equal ($4{,}233.0$ versus $4{,}243.5$). The combined policy is the only configuration that matches or exceeds both components in all four scenarios, so neither component alone suffices.

\subsection{Cross-Dataset Generalization}
\label{subsec:cross_dataset}

The CSE-CIC-IDS2018 block of Table~\ref{tab:master} repeats the comparison on an independently collected dataset. WebAttack replicates the CICIDS2017 pattern: static recall is markedly lower ($0.587$) than in any other scenario, and the adaptive policy achieves the largest backlog reduction of the study ($89.8\%$ relative to static), significant against both the static ($p=0.00004$) and the uniformly lowered baseline ($p=0.00143$). DDoS and BruteForce show the same qualitative picture as their CICIDS2017 counterparts: the static detector already has near-perfect recall, the static backlog is zero and all three policies are indistinguishable, although their curves were not fitted, so the formal stable-saturated classification is not confirmed. Together with Section~\ref{subsec:main_comparison}, the direction of the advantage, present where the static detector has room to improve and absent where it does not, reproduces across two datasets. This agreement is informative because the datasets differ in collection environment, attack tooling and benign background traffic, so the advantage is not an artifact of one capture. The one scenario in which the framework gives no finite guarantee, CSE-CIC-IDS2018 WebAttack, is examined with a hardware-grounded service-rate estimate in Section~\ref{subsec:corollary_validation}, where the stability condition is tested explicitly.

\subsection{Generalization Across Detector Architectures}
\label{subsec:multimodel}

Table~\ref{tab:multimodel} reports the median backlog on WebAttack (CICIDS2017, $10$ seeds) when the random forest is replaced by each of the other three architectures. Lemma~\ref{lem:threshold_monotonicity} depends on $f_\theta$ only through its scalar output, so the advantage should appear for any detector.

\begin{table}[t]
\centering
\caption{Median backlog (B) by detector architecture, WebAttack, CICIDS2017 (10 seeds).}
\label{tab:multimodel}
\begin{tabular}{lrrr}
\toprule
Architecture & Static & Global & Adaptive \\
\midrule
Random Forest        & 122{,}139.5 & 65{,}855.5 & 37{,}979.0 \\
Gradient Boosting     & 209{,}021.0 & 182{,}276.5 & 158{,}346.5 \\
Logistic Regression   & 58{,}367.5  & 57{,}730.0  & 54{,}759.5 \\
Multilayer Perceptron & 17{,}720.5  & 14{,}702.5  & 11{,}673.0 \\
\bottomrule
\end{tabular}
\end{table}

\begin{figure}[t]
\centering
\includegraphics[width=\columnwidth]{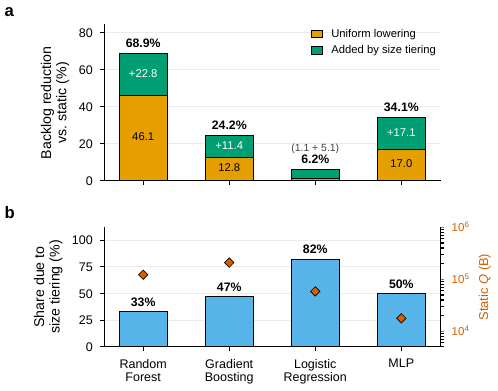}
\caption{Relative backlog reduction by detector architecture, WebAttack (CICIDS2017, 10 seeds). (a) Reduction versus the static policy, split into uniform lowering and the part added by size tiering (totals above bars; for logistic regression the two parts are given in parentheses). (b) Share of the reduction due to size tiering (bars, left axis) and static backlog (diamonds, right axis, log scale).}
\label{fig:multimodel_normalized}
\end{figure}

The ordering static $>$ global $>$ adaptive holds for all four architectures, so the advantage belongs to the threshold mechanism and not to the random forest. Absolute backlogs differ widely: the multilayer perceptron has roughly seven times lower static backlog than the random forest, which suggests an accuracy/deployability trade-off whose deployability side is not characterized on hardware here (Section~\ref{sec:discussion}). Fig.~\ref{fig:multimodel_normalized} splits each architecture's relative reduction into the part due to uniform lowering and the part added by size tiering (panel a), and shows the tiering share next to the static backlog (panel b).

The benefit is markedly uneven: $68.9\%$ for the random forest but only $6.2\%$ for logistic regression, despite the same ordering. Size tiering supplies $33\%$ of the random forest's improvement but $82\%$ of logistic regression's ($47\%$ and $50\%$ for gradient boosting and the multilayer perceptron), so the size-dependent component contributes most where uniform lowering helps least. A plausible but untested explanation is the density of each detector's scores between the static and lowered thresholds ($\tau\in[0.25,0.50]$): a linear model leaves few additional malicious flows in this band, limiting the headroom of any threshold-based mechanism. If so, the magnitude of the benefit is bounded by a property of the base detector, whereas the non-degradation guarantee of Lemma~\ref{lem:threshold_monotonicity} holds regardless.

\subsection{Validation of the Theoretical Bounds}
\label{subsec:theorem_validation}

Curve parameters are estimated per Section~\ref{subsec:curve_estimation} for the large-payload class. Table~\ref{tab:curve_params} reports them for all four CICIDS2017 scenarios, averaged over $10$ cross-validation partitionings, with the delay bounds of Theorem~\ref{thm:delay_bound}; $\hat T = 0$ was obtained in every partitioning for both policies.

\begin{table*}[t]
\centering
\caption{Fitted curve parameters and worst-case bounds, all four CICIDS2017 scenarios (mean over 10 CV partitionings; $\hat T=0$ for every scenario and policy). Margin $=R_{\mathrm{ad}}/\rho-1$. $D_{\max}=T+\sigma/R$ (Theorem~\ref{thm:delay_bound}) is given as mean $\pm$ std where the partitionings differ; PortScan, DDoS and BruteForce show zero variance across all 10 partitionings ($R_{\mathrm{st}}=R_{\mathrm{ad}}$ exactly).}
\label{tab:curve_params}
\scriptsize
\setlength{\tabcolsep}{3pt}
\begin{tabular}{lrrrrrrrr}
\toprule
Scenario & $\sigma$ (B) & $\rho$ (B/s) & $R_{\mathrm{st}}$ (B/s) & $R_{\mathrm{ad}}$ (B/s) & Margin (\%) & $D_{\max}^{\mathrm{st}}$ (s) & $D_{\max}^{\mathrm{ad}}$ (s) & Impr.\ (\%) \\
\midrule
WebAttack  & 2{,}597{,}932.7 & 57{,}754.3 & 83{,}086--85{,}021 & 84{,}849 & 46.9 & $30.94\pm0.31$ & $30.66\pm0.13$ & $0.89\pm1.24$ \\
PortScan   & 23{,}269.7 & 3{,}263.9 & 3{,}496.6 & 3{,}496.6 & 7.1 & 6.655 & 6.655 & 0.00 \\
DDoS       & 138.0 & 11{,}657.7 & 11{,}659.1 & 11{,}659.1 & 0.01 & 0.0118 & 0.0118 & 0.00 \\
BruteForce & 28{,}037.3 & 4{,}804.0 & 5{,}084.4 & 5{,}084.4 & 5.8 & 5.514 & 5.514 & 0.00 \\
\bottomrule
\end{tabular}
\end{table*}

\begin{figure}[t]
\centering
\includegraphics[width=\columnwidth]{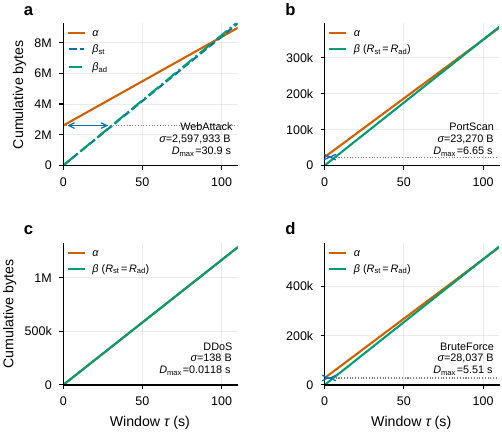}
\caption{Fitted arrival curve $\alpha$ and service curves $\beta$ for the four CICIDS2017 scenarios (large-payload class), using the parameters of Table~\ref{tab:curve_params}; dotted lines mark $\sigma$ and double-headed arrows mark $D_{\max}$. All service curves start at $\tau=0$ because the fitted latency is $\hat T=0$ in every scenario, not because $T$ is assumed zero (Definition~\ref{def:rate_latency} permits $T>0$). For PortScan, DDoS and BruteForce, $R_{\mathrm{st}}=R_{\mathrm{ad}}$ and one service curve is shown; in (a) the static and adaptive curves differ by $0.89\%$ in $D_{\max}$.}
\label{fig:nc_fit}
\end{figure}

On average $\rho < R_{\mathrm{st}} \leq R_{\mathrm{ad}}$ for WebAttack, which therefore occupies the stable-differentiating regime of Proposition~\ref{prop:regimes}(i) with a service-rate margin $(R_{\mathrm{ad}}/\rho - 1)$ of $46.9\%$. Theorem~\ref{thm:backlog_bound} predicts $\sup_t Q(t) \leq \sigma = 2{,}597{,}932.7$ bytes for both policies, and the largest backlog observed across all seeds is below this bound; by Corollary~\ref{cor:zero_latency} the bound does not distinguish the policies since $T=0$ for both. PortScan, DDoS and BruteForce occupy the stable-saturated regime, with $R_{\mathrm{st}} = R_{\mathrm{ad}}$ exactly and much tighter margins of $7.1\%$, $0.01\%$ and $5.8\%$. Fig.~\ref{fig:nc_fit} plots the fitted curves; the double-headed arrows mark $D_{\max}$ where it is large enough to draw.

On WebAttack the adaptive policy has a strictly smaller delay bound in $7$ of $10$ partitionings (equal in the other $3$, consistent with $R_{\mathrm{ad}}\ge R_{\mathrm{st}}$ of Lemma~\ref{lem:threshold_monotonicity}), with a mean improvement of $0.89\%$. A one-sided sign test on this split gives $p=0.172$, so the improvement is small and not statistically significant with ten partitionings. In the stable-saturated scenarios the delay bound is identical across policies. The $0.89\%$ improvement is far smaller than the $68.9\%$ measured backlog reduction of Table~\ref{tab:master}, which is expected: Theorem~\ref{thm:delay_bound} bounds delay under \emph{any} adversary satisfying Assumption~\ref{ass:adversary}, whereas the backlog figures describe the specific captured traffic, and a conservative guarantee need not track typical-case improvement (Section~\ref{subsec:disc_worst_vs_typical}).

\begin{figure}[t]
\centering
\includegraphics[width=\columnwidth]{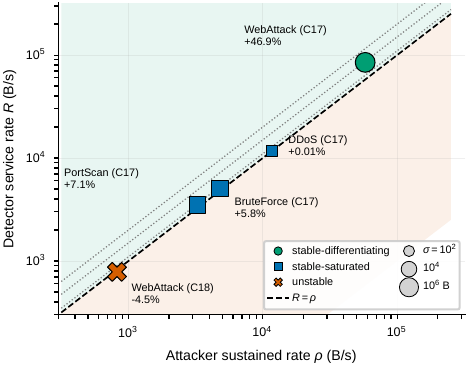}
\caption{Stability-margin map of the five scenarios with fitted parameters. Marker area scales with $\log_{10}\sigma$; labels give the margin $R/\rho-1$; the vertical bar on WebAttack (C17) spans the range of $R_{\mathrm{st}}$ over the 10 CV partitionings; dotted lines mark $R=1.1\rho$, $1.5\rho$ and $2\rho$. The three stable-saturated scenarios lie within $0.01$--$7.1\%$ of the boundary; WebAttack (C18) lies below it (unstable, Section~\ref{subsec:corollary_validation}).}
\label{fig:regime_map}
\end{figure}

Fig.~\ref{fig:regime_map} places all five estimated $(\rho, R)$ pairs on one plane, visualizing Proposition~\ref{prop:regimes} against real data.

The three stable-saturated scenarios sit remarkably close to the stability boundary, with margins of $7.1\%$ (PortScan), $5.8\%$ (BruteForce) and $0.01\%$ (DDoS, within measurement precision of equality), against $46.9\%$ for WebAttack. Although they are distinct attack types, they are consistently near-critical, which suggests that proximity to the boundary is better predicted by traffic character, numerous individually small flows (PortScan, DDoS, BruteForce) versus rare large flows (WebAttack), than by attack category, in line with Lemma~\ref{lem:additivity}. WebAttack (C18) lies below the boundary under both ordinal-time and wall-clock estimation (Section~\ref{subsec:corollary_validation}).

\subsection{Edge Deployment Evaluation}
\label{subsec:edge_results}

Table~\ref{tab:pi_benchmark} reports latency, throughput and memory of the random forest detector with the adaptive policy on the Raspberry Pi~5, WebAttack scenario.

\begin{table}[t]
\centering
\caption{Raspberry Pi 5 hardware benchmark, WebAttack detector.}
\label{tab:pi_benchmark}
\begin{tabular}{lr}
\toprule
Metric & Value \\
\midrule
Single-flow latency, median (steady-state) & 24.8 ms \\
Single-flow latency, 99th percentile        & 26.7 ms \\
Amortized throughput (mean of 3 repeats)    & 335{,}879 flows/s \\
Model artifact size                         & 1.17 MB \\
Resident memory (RSS)                       & 252.5 MB \\
Device temperature range during measurement & $43$--$51\,^\circ$C \\
\bottomrule
\end{tabular}
\end{table}

No thermal throttling occurred: the temperature stayed at least $14^\circ\mathrm{C}$ below the $65^\circ\mathrm{C}$ deferral threshold. The single-flow latency is a steady-state value; during warm-up it was transiently lower ($\approx$13.5~ms), which is not attributed to temperature, confirmed absent by logging, and is consistent with CPU frequency scaling on ARM single-board computers. Table~\ref{tab:pi_multiseed} repeats the static-versus-adaptive comparison on-device over $10$ seeds for WebAttack and PortScan.

\begin{table}[t]
\centering
\caption{On-device (Raspberry Pi 5) policy comparison, 10 seeds.}
\label{tab:pi_multiseed}
\begin{tabular}{lrrc}
\toprule
Scenario & Median $Q_{\mathrm{st}}$ & Median $Q_{\mathrm{ad}}$ & Wilcoxon $p$ \\
\midrule
WebAttack & 101{,}916.0 & 52{,}422.5 & $0.00195$ \\
PortScan  & 9{,}059.5   & 5{,}102.0  & $0.031$ \\
\bottomrule
\end{tabular}
\end{table}

\begin{figure}[t]
\centering
\includegraphics[width=\columnwidth]{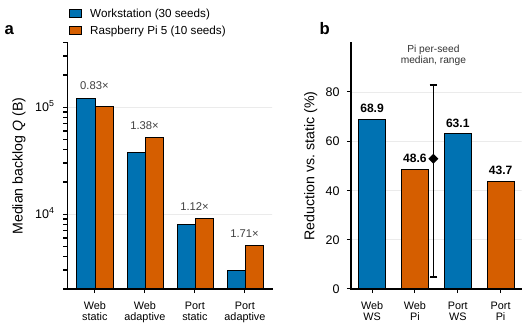}
\caption{Workstation (WS, 30 seeds) versus Raspberry Pi 5 (Pi, 10 seeds). (a) Median backlog, with the on-device/workstation ratio above each pair. (b) Relative reduction computed from the medians, with the value above each bar; the black marker shows the on-device per-seed median and range for WebAttack ($52.9\%$, $4.8$--$82.9\%$). The adaptive policy improved on all $10$ WebAttack seeds and on $6$ PortScan seeds (tied on $4$, worse on none).}
\label{fig:pi_fidelity}
\end{figure}

On WebAttack the adaptive policy has lower backlog than the static policy on all $10$ of $10$ seeds. On PortScan it is never worse (0 of 10 seeds), strictly better on 6 and identical on the remaining 4. Both comparisons reproduce the direction of the workstation results of Table~\ref{tab:master}, with smaller reductions on WebAttack ($48.6\%$ versus $68.9\%$) and PortScan ($43.7\%$ versus $63.1\%$), so the advantage does not depend on workstation-class resources. Fig.~\ref{fig:pi_fidelity} compares the two environments.

The largest deviation (PortScan, adaptive: $1.71\times$) occurs on the scenario with the smallest absolute backlog, where a difference of a few thousand bytes is a large ratio; with only $10$ on-device seeds against $30$, a noisier median is the more plausible explanation than a systematic hardware effect, particularly since the static ratios ($0.83\times$ and $1.12\times$) deviate in both directions.

\subsection{Hardware-Grounded Instantiation of the Stability Condition}
\label{subsec:corollary_validation}

Theorems~\ref{thm:backlog_bound} and~\ref{thm:delay_bound} require $\rho \leq R$. We evaluate this condition with the service rate measured on the deployment hardware, in place of the workstation estimate of Section~\ref{subsec:theorem_validation}, using two estimators. The first divides the total malicious byte volume by the documented capture duration, giving $\hat\rho \approx 341{,}374$ bytes/s; against the measured on-device throughput as a raw byte rate this suggests a margin of about $653\times$. We report it only to note that it is uninformative: it averages arrival intensity over the capture, which discards the burst structure that $\sigma$ is meant to capture, and compares against raw throughput on arbitrary traffic instead of the rate of \emph{correctly detected malicious} bytes required by Assumption~\ref{ass:detector}.

The second estimator uses the wall-clock timestamps available in CSE-CIC-IDS2018, unlike CICIDS2017 whose public feature sets retain none, to estimate $(\sigma,\rho)$, and the on-device cumulative correctly detected malicious byte process to estimate $R$, following the protocol of Section~\ref{subsec:theorem_validation}. For CSE-CIC-IDS2018 WebAttack this gives $\hat\sigma = 744{,}910$ bytes, $\hat\rho = 820.71$ bytes/s and $\hat R = 783.83$ bytes/s, so $\rho > R$: the scenario is in the unstable regime of Proposition~\ref{prop:regimes}(iii) for the on-device detector, and no finite bound of the form of Theorems~\ref{thm:backlog_bound}--\ref{thm:delay_bound} applies. This is consistent with the static recall of $0.587$ in Table~\ref{tab:master} and corroborates the instability found independently with ordinal (flow-index) time on the same scenario. The stability condition is thus an empirically detectable property of an attack--detector pairing, not one that holds trivially.

\subsection{Empirical Evaluation Under Crafted Adversarial Evasion}
\label{subsec:adversarial_eval}

Sections~\ref{subsubsec:crafted_evasion} and~\ref{sec:proposed_defense} argue that the framework subsumes crafted feature-space evasion and that the non-degradation guarantee survives payload-size manipulation (Corollary~\ref{cor:size_gaming}). We test both claims against six attacks: four fixed-budget attacks under an $L_\infty$ bound of $\epsilon=0.3$ in standardized feature space (FGSM, BIM, PGD, MI-FGSM), one minimal-perturbation attack (DeepFool) and one query-based black-box attack on the deployed random forest (ZOO). The first five are crafted against a distilled surrogate and evaluated for transfer, as is standard against non-differentiable targets; ZOO needs no surrogate because it estimates gradients through queries. The evaluation uses $190$ CICIDS2017 WebAttack flows that the static policy correctly identifies as malicious before the attack. Table~\ref{tab:adversarial_eval} reports the attack success rate (ASR) against the static policy; the additional catch rate, the fraction of \emph{all} $190$ flows that evade the static policy yet are caught by the adaptive policy; and the tier-shift rate, the fraction of adversarial flows whose payload size crosses a tier boundary of Eq.~\eqref{eq:adaptive_threshold}.

\begin{table}[t]
\centering
\caption{Crafted evasion evaluation, WebAttack (CICIDS2017), $n=190$.}
\label{tab:adversarial_eval}
\begin{tabular}{lrrr}
\toprule
Attack & ASR (static) & Add'l caught (adaptive) & Tier-shift rate \\
\midrule
FGSM     & 1.000 & 1.1\%  & 93.7\% \\
BIM      & 1.000 & 1.1\%  & 91.1\% \\
PGD      & 1.000 & 1.1\%  & 91.1\% \\
MI-FGSM  & 1.000 & 1.1\%  & 93.7\% \\
DeepFool & 1.000 & 31.1\% & 37.9\% \\
ZOO      & 0.937 & 67.4\% & 26.8\% \\
\bottomrule
\end{tabular}
\end{table}

\begin{figure}[t]
\centering
\includegraphics[width=\columnwidth]{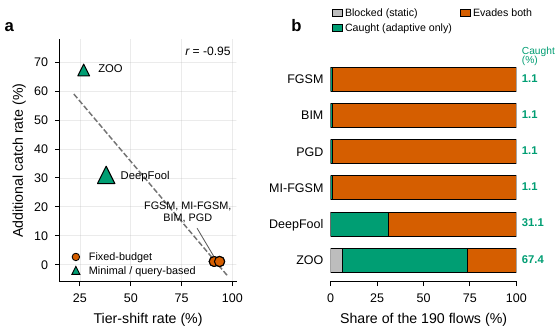}
\caption{Crafted-evasion evaluation, WebAttack (CICIDS2017, $n=190$). (a) Additional catch rate under the adaptive policy versus tier-shift rate; marker area scales with $\log_{10}$ of the mean $L_2$ perturbation, circles are fixed-budget attacks and triangles are minimal-perturbation or query-based attacks; dashed line: least-squares fit. (b) Outcome of the $190$ flows per attack: blocked by the static policy, evading the static but caught by the adaptive policy (value in the right column, in percent), and evading both.}
\label{fig:adversarial_eval}
\end{figure}

All six attacks succeed against the static policy ($\mathrm{ASR}\geq 93.7\%$), so the evaluated detector, like those in the literature, is not inherently robust to crafted perturbation, which Section~\ref{subsubsec:crafted_evasion} does not claim. The additional catch rate under the adaptive policy varies by almost two orders of magnitude, from $1.1\%$ for the fixed-budget attacks to $67.4\%$ for ZOO, and tracks the tier-shift rate (Fig.~\ref{fig:adversarial_eval}; Pearson $r=-0.95$ over the six attacks).

The pattern has a direct mechanistic explanation. The fixed-budget attacks perturb every feature inside the $L_\infty$ ball, including the two payload-length features from which $b_i$ is computed (Section~\ref{subsec:preprocessing}), so all four show closely matched tier-shift rates ($91$--$94\%$). DeepFool and ZOO search for a minimal or query-efficient perturbation and evidently favor directions other than payload size, which leaves $b_i$ and hence the threshold tier comparatively unchanged. This is an empirical, per-attack outcome, not a property guaranteed by Corollary~\ref{cor:size_gaming}, which bounds the \emph{worst case} of an adversary that targets payload size; no such targeted attack is included here. What the six attacks do establish is the corollary's premise in practice: even the fixed-budget attacks, whose tier-shift rates substantially suppress the adaptive policy's additional benefit, do not reduce it to zero, and the additional catch rate stays strictly positive ($1.1\%$) in every case.

\section{Discussion}
\label{sec:discussion}

\subsection{The Three-Regime Interpretation}
\label{subsec:disc_regimes}

The regime classification of Proposition~\ref{prop:regimes} unifies the results. CICIDS2017 WebAttack is stable-differentiating, the only scenario where the fitted service rate, and hence the delay bound, differs between policies. PortScan, DDoS and BruteForce are stable-saturated: the policies have the same service rate and the same worst-case bounds, so the adaptive policy adds nothing to the guarantee. This does not mean it adds nothing to the measured traffic: on PortScan the adaptive policy still reduces the median backlog significantly below the uniformly lowered baseline ($p=0.0022$), whereas on DDoS and BruteForce it only matches that baseline. The regimes thus describe the guarantee, and the typical-case gain can exceed what the guarantee predicts. CSE-CIC-IDS2018 WebAttack is \emph{unstable} under the hardware-grounded estimate of Section~\ref{subsec:corollary_validation}, on the scenario with the lowest static recall; its $89.8\%$ typical-case reduction is the largest in the study, yet it is the one case for which the framework offers no deterministic backstop. This reflects the worst-case/typical-case distinction below, not a contradiction. For the four fitted CICIDS2017 scenarios, the correspondence between regime and detection difficulty is in our view the central empirical finding: the bound's applicability and tightness track real variation in detection difficulty.

\subsection{Worst-Case Guarantees versus Typical-Case Performance}
\label{subsec:disc_worst_vs_typical}

The $0.89\%$ delay-bound improvement on WebAttack is far smaller than the $68.9\%$ measured backlog reduction. This follows from Section~\ref{subsec:backlog_metric}: Theorem~\ref{thm:delay_bound} bounds delay under the least favorable arrival pattern admissible under Assumption~\ref{ass:adversary}, which need not resemble the captured traffic. A worst-case guarantee that improved as much as typical-case performance would suggest that $\alpha_{\sigma,\rho}$ constrains the adversary no more than the calibration data does, undermining the coverage of unobserved traffic that motivates the formulation. The backlog reduction thus characterizes realistic attack traffic and the delay bound a guarantee that persists under traffic seen in neither dataset.

The two quantities answer different operational questions and should be read together. The measured backlog tells an operator how much malicious volume the policy leaves undetected on traffic that resembles the captured data, and is the figure to consult when comparing policies in the expected case. The delay bound tells the operator how long a byte of malicious traffic can wait before detection in the worst admissible case, and is the figure to consult when the consequence of a miss is severe. That the adaptive policy improves the first substantially and the second only marginally is therefore not a contradiction but a statement about where its benefit lies: it removes misses concentrated in a payload-skewed subset of flows, which lowers the typical-case volume, without changing the burst and sustained-rate structure that the worst-case bound is built from.

\subsection{Practical Use of the Framework}
\label{subsec:disc_implications}

The closed forms of Theorems~\ref{thm:backlog_bound} and~\ref{thm:delay_bound} can be used directly for provisioning. After estimating $(\sigma,\rho)$ and $(R,T)$ for a deployment (Section~\ref{subsec:envelope_estimation}), an operator first checks the stability condition $\rho\le R$; if it fails, the current operating point has no finite bound, and only a change that raises $R$ above $\rho$, such as a lower threshold or a better detector, can restore one. If it holds, the delay target $d^\star>T$ is met whenever $R\ge\sigma/(d^\star-T)$, which turns a latency requirement into a minimum service rate, and Lemma~\ref{lem:threshold_monotonicity} states the direction in which lowering the threshold moves $R$. The framework thus links a threshold choice to a worst-case consequence, which a recall target alone cannot do.

That flow-count recall can stay almost unchanged while byte-weighted backlog varies substantially (Section~\ref{sec:results}) suggests that the byte-weighted, worst-case formalization of Section~\ref{sec:threat_model} captures a dimension of detection risk invisible to conventional evaluation. It applies independently of the proposed mechanism: any detection policy, static or adaptive, admits a service-curve estimate via Lemma~\ref{lem:envelope} and can be placed in the regime classification, which allows policies to be compared by their worst-case guarantees and not only by empirical accuracy.

\subsection{Design Alternatives and Limitations}
\label{subsec:disc_limitations}
\label{subsec:disc_design_space}

\emph{Design alternatives.} Three alternatives were evaluated qualitatively during design and found inadequate; we report them for their diagnostic value, without numerical results. A detector-confidence trigger did not activate, because the random forest's probabilities concentrate near $0$ and $1$ rather than near the decision boundary. A traffic-volume trigger was unreliable because the backlog is carried by isolated high-payload flows, not bursts, and burst calibration with the sample standard deviation was sensitive to a few outliers. A continuous, linearly interpolated threshold under-performed the piecewise design by allocating too little reduction to intermediate payloads.

\emph{Limitations.} Several limitations apply. First, CICIDS2017 curve estimation uses ordinal flow order because the public feature sets retain no per-flow timestamps; the CSE-CIC-IDS2018 estimate uses wall-clock time and agrees with the ordinal-time finding on the one scenario where both exist, but this agreement is not established elsewhere. Second, the edge evaluation covers only the random forest, so the accuracy/inference-cost trade-off suggested by Table~\ref{tab:multimodel} is not characterized on the platform. Third, thresholds and breakpoints are evaluated at one configuration, without a systematic search. Fourth, the study covers seven scenarios and one edge platform, and generalization beyond them is not established. Fifth, the crafted-evasion evaluation covers one scenario and one detector, the gradient-based attacks are crafted against a surrogate and evaluated for transfer (a transfer-fidelity assumption), and none targets payload size explicitly, so it validates the premise of Corollary~\ref{cor:size_gaming} and not its worst case. Sixth, the adaptive policy trades a small precision loss (at most $0.23$ percentage points here) for lower backlog, which matters where false alarms are costly.

\section{Conclusion and Future Work}
\label{sec:conclusion}

This paper formalized intrusion detection under an adversary of bounded burst and rate with network calculus and derived two closed-form guarantees for a byte-weighted notion of risk: a worst-case bound on the undetected malicious backlog (Theorem~\ref{thm:backlog_bound}) and a worst-case delay bound that is strictly decreasing in the detector's service rate (Theorem~\ref{thm:delay_bound}, Corollary~\ref{cor:monotonicity}). Motivated by this sensitivity, we proposed an adaptive, payload-size-indexed threshold and proved that its service rate matches or exceeds that of a static threshold (Lemma~\ref{lem:threshold_monotonicity}), including under payload-size manipulation (Corollary~\ref{cor:size_gaming}). Across four CICIDS2017 and three CSE-CIC-IDS2018 scenarios, four detector architectures, a Raspberry Pi~5 and six crafted evasion attacks, the adaptive policy never increased the median backlog and significantly reduced it wherever the static detector had room to improve, at a precision cost of at most $0.23$ percentage points. The corresponding improvement in the delay bound was small ($0.89\%$ on the only differentiating scenario) and not statistically significant. The additional catch rate under crafted evasion stayed strictly positive and was strongly associated ($r=-0.95$, six attacks) with the attack's tendency to perturb payload size. The hardware-grounded check identified a boundary case, CSE-CIC-IDS2018 WebAttack, in which no finite guarantee applies to either policy, which shows that the stability condition is a practically relevant property and not a formality.

Future work includes a systematic search over the thresholds and breakpoints, possibly guided by the closed-form dependence of $D_{\max}$ on $R$; extending the arrival-curve formalism to adversaries whose $(\sigma,\rho)$ varies in response to the defense; characterizing the accuracy--deployability trade-off across edge platforms and detector families; evaluating an attacker that explicitly preserves payload size, which would test Corollary~\ref{cor:size_gaming} under its intended adversary; and extending wall-clock curve estimation, available only where per-flow timestamps are retained, to more scenarios and datasets.

\section*{Acknowledgment}
This work was supported by the Connectivity Innovation Network (CIN), Charles Sturt University, under Project ID 104144. The authors thank CIN for its financial support and their colleagues at Charles Sturt University for their contributions to this study. Besides, the authors used LLMs solely to improve the manuscript's language and clarity; they take full responsibility for all original research content.

\bibliographystyle{IEEEtran}
\bibliography{refs}

@article{cruz1991calculus,
  author  = {Cruz, R. L.},
  title   = {A calculus for network delay, Part I: Network elements in isolation},
  journal = {IEEE Transactions on Information Theory},
  volume  = {37},
  pages   = {114--131},
  year    = {1991},
  doi     = {10.1109/18.61109},
  note    = {doi: \url{https://doi.org/10.1109/18.61109}}
}

@article{cruz1991calculusII,
  author  = {Cruz, R. L.},
  title   = {A calculus for network delay, Part {II}: Network analysis},
  journal = {IEEE Transactions on Information Theory},
  volume  = {37},
  pages   = {132--141},
  year    = {1991},
  doi     = {10.1109/18.61110},
  note    = {doi: \url{https://doi.org/10.1109/18.61110}}
}

@article{leboudec1998application,
  author  = {{Le Boudec}, Jean-Yves},
  title   = {Application of network calculus to guaranteed service networks},
  journal = {IEEE Transactions on Information Theory},
  volume  = {44},
  pages   = {1087--1096},
  year    = {1998},
  doi     = {10.1109/18.669170},
  note    = {doi: \url{https://doi.org/10.1109/18.669170}}
}

@article{breiman2001random,
  author  = {Breiman, Leo},
  title   = {Random forests},
  journal = {Machine Learning},
  volume  = {45},
  pages   = {5--32},
  year    = {2001},
  doi     = {10.1023/A:1010933404324},
  note    = {doi: \url{https://doi.org/10.1023/A:1010933404324}}
}

@article{roshan2024boosting,
  author  = {Roshan, Khushnaseeb and Zafar, Aasim},
  title   = {Boosting robustness of network intrusion detection systems: A novel two phase defense strategy against untargeted white-box optimization adversarial attack},
  journal = {Expert Systems with Applications},
  volume  = {249},
  pages   = {123567},
  year    = {2024},
  doi     = {10.1016/j.eswa.2024.123567},
  note    = {doi: \url{https://doi.org/10.1016/j.eswa.2024.123567}}
}

@article{hu2025tnd,
  author  = {Hu, Zhichao and Kong, Dewen and Miao, Junzhong and Guo, Qing and Du, Gang and Liu, Likun and Ma, Lina and Yu, Xiangzhan},
  title   = {{TND}: Two-stage non-invasive defense of intrusion detection system from adversarial attack},
  journal = {Computer Networks},
  volume  = {265},
  pages   = {111287},
  year    = {2025},
  doi     = {10.1016/j.comnet.2025.111287},
  note    = {doi: \url{https://doi.org/10.1016/j.comnet.2025.111287}}
}

@article{paya2024apollon,
  author  = {Paya, Antonio and Arroni, Sergio and Garc\'{i}a-D\'{i}az, Vicente and G\'{o}mez, Alberto},
  title   = {Apollon: A robust defense system against adversarial machine learning attacks in intrusion detection systems},
  journal = {Computers \& Security},
  volume  = {136},
  pages   = {103546},
  year    = {2024},
  doi     = {10.1016/j.cose.2023.103546},
  note    = {doi: \url{https://doi.org/10.1016/j.cose.2023.103546}}
}

@article{huang2025dimensional,
  author  = {Huang, Mengdie and Lin, Yingjun and Chen, Xiaofeng and Bertino, Elisa},
  title   = {Dimensional robustness certification for deep neural networks in network intrusion detection systems},
  journal = {ACM Transactions on Privacy and Security},
  volume  = {28},
  pages   = {1--33},
  year    = {2025},
  doi     = {10.1145/3715121},
  note    = {doi: \url{https://doi.org/10.1145/3715121}}
}

@article{alhussien2024constraining,
  author  = {Alhussien, Nour and Aleroud, Ahmed and Melhem, Abdullah},
  title   = {Constraining adversarial attacks on network intrusion detection systems: Transferability and defense analysis},
  journal = {IEEE Transactions on Network and Service Management},
  volume  = {21},
  pages   = {2751--2772},
  year    = {2024},
  doi     = {10.1109/TNSM.2024.3357316},
  note    = {doi: \url{https://doi.org/10.1109/TNSM.2024.3357316}}
}

@article{wang2024progen,
  author  = {Wang, Minxiao and Yang, Ning and Forcade-Perkins, Nicolas J. and Weng, Ning},
  title   = {{ProGen}: Projection-based adversarial attack generation against network intrusion detection},
  journal = {IEEE Transactions on Information Forensics and Security},
  volume  = {19},
  pages   = {5476--5491},
  year    = {2024},
  doi     = {10.1109/TIFS.2024.3402155},
  note    = {doi: \url{https://doi.org/10.1109/TIFS.2024.3402155}}
}

@article{ding2024tmggan,
  author  = {Ding, Hongwei and Sun, Yu and Huang, Nana and Shen, Zhidong and Cui, Xiaohui},
  title   = {{TMG-GAN}: Generative adversarial networks-based imbalanced learning for network intrusion detection},
  journal = {IEEE Transactions on Information Forensics and Security},
  volume  = {19},
  pages   = {1156--1167},
  year    = {2024},
  doi     = {10.1109/TIFS.2023.3331240},
  note    = {doi: \url{https://doi.org/10.1109/TIFS.2023.3331240}}
}

@article{paul2026advscan,
  author  = {Paul, Robi and Zuzak, Michael},
  title   = {{AdvScan}: Black-box adversarial example detection at runtime through power analysis},
  journal = {IEEE Transactions on Information Forensics and Security},
  volume  = {21},
  pages   = {2102--2115},
  year    = {2026},
  doi     = {10.1109/TIFS.2026.3663053},
  note    = {doi: \url{https://doi.org/10.1109/TIFS.2026.3663053}}
}

@article{zhao2024gan,
  author  = {Zhao, Xinxing and Fok, Kar Wai and Thing, Vrizlynn L. L.},
  title   = {Enhancing network intrusion detection performance using generative adversarial networks},
  journal = {Computers \& Security},
  volume  = {145},
  pages   = {104005},
  year    = {2024},
  doi     = {10.1016/j.cose.2024.104005},
  note    = {doi: \url{https://doi.org/10.1016/j.cose.2024.104005}}
}

@article{he2024nidsvis,
  author  = {He, Ke and Kim, Dan Dongseong and Asghar, Muhammad Rizwan},
  title   = {{NIDS-Vis}: Improving the generalized adversarial robustness of network intrusion detection system},
  journal = {Computers \& Security},
  volume  = {145},
  pages   = {104028},
  year    = {2024},
  doi     = {10.1016/j.cose.2024.104028},
  note    = {doi: \url{https://doi.org/10.1016/j.cose.2024.104028}}
}

@article{huang2025card,
  author  = {Huang, Mengdie and Lin, Yingjun and Li, Ninghui and Chen, Xiaofeng and Bertino, Elisa},
  title   = {{CARD}: Robustness-preserving transfer learning for network intrusion detection via contrastive adversarial representation distillation},
  journal = {IEEE Transactions on Dependable and Secure Computing},
  volume  = {22},
  pages   = {5134--5151},
  year    = {2025},
  doi     = {10.1109/TDSC.2025.3562600},
  note    = {doi: \url{https://doi.org/10.1109/TDSC.2025.3562600}}
}

@article{zhang2025explainable,
  author  = {Zhang, Hangsheng and Han, Dongqi and Zhuang, Shangyuan and Wang, Zhiliang and Sun, Jiyan and Liu, Yinlong and Liu, Jiqiang and Dong, Jinsong},
  title   = {Explainable and transferable adversarial attack for {ML-based} network intrusion detectors},
  journal = {IEEE Transactions on Dependable and Secure Computing},
  volume  = {22},
  pages   = {5090--5107},
  year    = {2025},
  doi     = {10.1109/TDSC.2025.3560486},
  note    = {doi: \url{https://doi.org/10.1109/TDSC.2025.3560486}}
}

@article{rashid2025mtd,
  author  = {Rashid, Aqib and Such, Jose},
  title   = {Effectiveness of moving target defenses for adversarial attacks in {ML-based} malware detection},
  journal = {IEEE Transactions on Dependable and Secure Computing},
  volume  = {22},
  pages   = {3885--3900},
  year    = {2025},
  doi     = {10.1109/TDSC.2025.3542237},
  note    = {doi: \url{https://doi.org/10.1109/TDSC.2025.3542237}}
}

@article{sun2025gan,
  author  = {Sun, Hui and Zhu, Tianqing and Li, Jie and Zhou, Wanlei},
  title   = {Average and strict {GAN-based} reconstruction for adversarial example detection},
  journal = {IEEE Transactions on Dependable and Secure Computing},
  volume  = {22},
  pages   = {4344--4361},
  year    = {2025},
  doi     = {10.1109/TDSC.2025.3545879},
  note    = {doi: \url{https://doi.org/10.1109/TDSC.2025.3545879}}
}

@article{li2026bayesian,
  author  = {Li, Zhengye and Tong, Jianheng and Liu, Xiufeng},
  title   = {Principled uncertainty decomposition with Bayesian ensemble transformers for trustworthy intrusion detection},
  journal = {IEEE Transactions on Dependable and Secure Computing},
  volume  = {23},
  pages   = {9567--9584},
  year    = {2026},
  doi     = {10.1109/TDSC.2026.3694131},
  note    = {doi: \url{https://doi.org/10.1109/TDSC.2026.3694131}}
}

@article{chen2026sage,
  author  = {Chen, Jing and Gungor, Onat and Shang, Zhengli and Rosing, Tajana},
  title   = {{SAGE}: Sample-aware guarding engine for robust intrusion detection against adversarial attacks},
  journal = {Computer Networks},
  volume  = {289},
  pages   = {112784},
  year    = {2026},
  doi     = {10.1016/j.comnet.2026.112784},
  note    = {doi: \url{https://doi.org/10.1016/j.comnet.2026.112784}}
}

@article{li2024vaegan,
  author  = {Li, Zhengfa and Huang, Chuanhe and Qiu, Wanyu},
  title   = {An intrusion detection method combining variational auto-encoder and generative adversarial networks},
  journal = {Computer Networks},
  volume  = {253},
  pages   = {110724},
  year    = {2024},
  doi     = {10.1016/j.comnet.2024.110724},
  note    = {doi: \url{https://doi.org/10.1016/j.comnet.2024.110724}}
}

@article{hao2026morph,
  author  = {Hao, Truong Duc and Hoang, Hong Huy and Hien, Le Hong and Huynh, Dang Van and Le-Trung, Quan and Pham, Van-Hau and Duy, Phan The},
  title   = {{MORPH-IDS}: A context-driven multi-agent reinforcement learning framework for drift-aware moving target defense in adversarial-robust intrusion detection},
  journal = {Computer Networks},
  volume  = {287},
  pages   = {112541},
  year    = {2026},
  doi     = {10.1016/j.comnet.2026.112541},
  note    = {doi: \url{https://doi.org/10.1016/j.comnet.2026.112541}}
}

@article{daga2026noise,
  author  = {Daga, Miit and Anand, Abhinav and Ramu, Swarna Priya},
  title   = {Random but predictable: A zero-cost noise probe for adversarial fragility in Industrial {IoT} intrusion detection},
  journal = {Computer Networks},
  volume  = {289},
  pages   = {112688},
  year    = {2026},
  doi     = {10.1016/j.comnet.2026.112688},
  note    = {doi: \url{https://doi.org/10.1016/j.comnet.2026.112688}}
}

@article{keskin2026reliability,
  author  = {Keskin, Fesih},
  title   = {Reliability-aware lightweight network-flow intrusion detection for {IoT} and {IIoT} edge communication networks},
  journal = {Computer Networks},
  volume  = {288},
  pages   = {112629},
  year    = {2026},
  doi     = {10.1016/j.comnet.2026.112629},
  note    = {doi: \url{https://doi.org/10.1016/j.comnet.2026.112629}}
}

@article{kumar2025nidsda,
  author  = {Kumar, Vivek and Kumar, Kamal and Singh, Maheep and Kumar, Neeraj},
  title   = {{NIDS-DA}: Detecting functionally preserved adversarial examples for network intrusion detection system using deep autoencoders},
  journal = {Expert Systems with Applications},
  volume  = {270},
  pages   = {126513},
  year    = {2025},
  doi     = {10.1016/j.eswa.2025.126513},
  note    = {doi: \url{https://doi.org/10.1016/j.eswa.2025.126513}}
}

@article{wu2025incremental,
  author  = {Wu, Xiaodong and Jin, Zhigang and Chen, Xuyang and Zhou, Junyi and Liu, Kai},
  title   = {Boosting incremental intrusion detection system with adversarial samples},
  journal = {Expert Systems with Applications},
  volume  = {271},
  pages   = {126632},
  year    = {2025},
  doi     = {10.1016/j.eswa.2025.126632},
  note    = {doi: \url{https://doi.org/10.1016/j.eswa.2025.126632}}
}

@article{altay2026streaming,
  author  = {Altay, Aykut T.},
  title   = {Gradient-guided stress adaptation for streaming intrusion detection under degraded telemetry},
  journal = {Expert Systems with Applications},
  volume  = {327},
  pages   = {132742},
  year    = {2026},
  doi     = {10.1016/j.eswa.2026.132742},
  note    = {doi: \url{https://doi.org/10.1016/j.eswa.2026.132742}}
}

@article{randhawa2024evasion,
  author  = {Randhawa, Rizwan Hamid and Aslam, Nauman and Alauthman, Mohammad and Khalid, Muhammad and Rafiq, Husnain},
  title   = {Deep reinforcement learning based evasion generative adversarial network for botnet detection},
  journal = {Future Generation Computer Systems},
  volume  = {150},
  pages   = {294--302},
  year    = {2024},
  doi     = {10.1016/j.future.2023.09.011},
  note    = {doi: \url{https://doi.org/10.1016/j.future.2023.09.011}}
}

@article{arimanda2026flids,
  author  = {Arimanda, Nandini and Radhakrishnan, Ramya Vaishnavi and U, Padmavathi},
  title   = {{FL-IDS}++: A dynamic federated learning framework for intrusion detection with personalized {non-IID} data, adversarial resilience and energy-efficient lightweight models},
  journal = {Future Generation Computer Systems},
  volume  = {177},
  pages   = {108234},
  year    = {2026},
  doi     = {10.1016/j.future.2025.108234},
  note    = {doi: \url{https://doi.org/10.1016/j.future.2025.108234}}
}

@article{dong2026multitask,
  author  = {Dong, Huiyao and Kotenko, Igor},
  title   = {Flexible multi-task learning framework for {IoT} network intrusion detection: Soft parameter sharing and adaptive resampling},
  journal = {Future Generation Computer Systems},
  volume  = {185},
  pages   = {108684},
  year    = {2026},
  doi     = {10.1016/j.future.2026.108684},
  note    = {doi: \url{https://doi.org/10.1016/j.future.2026.108684}}
}

@article{wang2026distill,
  author  = {Wang, Haofan and Kandah, Farah},
  title   = {Knowledge distillation-based multi-optimization intrusion detection system},
  journal = {Future Generation Computer Systems},
  volume  = {180},
  pages   = {108296},
  year    = {2026},
  doi     = {10.1016/j.future.2025.108296},
  note    = {doi: \url{https://doi.org/10.1016/j.future.2025.108296}}
}

@article{li2026candice,
  author  = {Li, Shuhua and Du, Ruiying and Chen, Jing and He, Kun and Wu, Cong and Feng, Yebo},
  title   = {{CANDICE}: An explainable and intelligent framework for network intrusion detection},
  journal = {Future Generation Computer Systems},
  volume  = {175},
  pages   = {108059},
  year    = {2026},
  doi     = {10.1016/j.future.2025.108059},
  note    = {doi: \url{https://doi.org/10.1016/j.future.2025.108059}}
}

@article{tabatabaee2024drr,
  author  = {Tabatabaee, Seyed Mohammadhossein and Bouillard, Anne and {Le Boudec}, Jean-Yves},
  title   = {Worst-case delay analysis of time-sensitive networks with deficit round-robin},
  journal = {IEEE/ACM Transactions on Networking},
  volume  = {32},
  pages   = {1967--1982},
  year    = {2024},
  doi     = {10.1109/TNET.2023.3332247},
  note    = {doi: \url{https://doi.org/10.1109/TNET.2023.3332247}}
}

@article{wang2026tsn,
  author  = {Wang, Huizi and Sun, Lei and Wang, Jianquan and Zhang, Ronghui and Gong, Yongkang and Nallanathan, Arumugam and Yuen, Chau},
  title   = {An accuracy-enhanced delay upper bound model for in-vehicle time-sensitive networking with network calculus},
  journal = {IEEE Transactions on Vehicular Technology},
  volume  = {75},
  pages   = {5285--5300},
  year    = {2026},
  doi     = {10.1109/TVT.2025.3615953},
  note    = {doi: \url{https://doi.org/10.1109/TVT.2025.3615953}}
}

@article{wang2026tail,
  author  = {Wang, Ruilin and He, Feng and Li, Ershuai},
  title   = {Tail delay bound analysis and performance optimization for hierarchical {SPMA} via stochastic network calculus},
  journal = {IEEE Transactions on Communications},
  volume  = {74},
  pages   = {14450--14464},
  year    = {2026},
  doi     = {10.1109/TCOMM.2026.3734302},
  note    = {doi: \url{https://doi.org/10.1109/TCOMM.2026.3734302}}
}

@article{wang2024s2cgan,
  author  = {Wang, Caihong and Xu, Du and Li, Zonghang and Niyato, Dusit},
  title   = {Effective intrusion detection in highly imbalanced {IoT} networks with lightweight {S2CGAN-IDS}},
  journal = {IEEE Internet of Things Journal},
  volume  = {11},
  pages   = {15140--15151},
  year    = {2024},
  doi     = {10.1109/JIOT.2023.3342638},
  note    = {doi: \url{https://doi.org/10.1109/JIOT.2023.3342638}}
}

@article{saleem2026fewshot,
  author  = {Saleem, Ahsan and Hamouda, Walaa},
  title   = {Lightweight federated few-shot learning-based network intrusion detection for resource-constrained {IoT} devices},
  journal = {IEEE Internet of Things Journal},
  volume  = {13},
  pages   = {15250--15264},
  year    = {2026},
  doi     = {10.1109/JIOT.2026.3652009},
  note    = {doi: \url{https://doi.org/10.1109/JIOT.2026.3652009}}
}

@article{panopio2026deployable,
  author  = {Panopio, Ariel Justine N. and Abushahla, Hamza A. and Sajun, Ali Reza and Alawnah, Sameer and Aloul, Fadi and Zualkernan, Imran},
  title   = {From sensor to server: Deployable lightweight {ML} for {IoT} intrusion detection across network layers},
  journal = {IEEE Internet of Things Journal},
  volume  = {13},
  pages   = {30483--30517},
  year    = {2026},
  doi     = {10.1109/JIOT.2026.3680712},
  note    = {doi: \url{https://doi.org/10.1109/JIOT.2026.3680712}}
}

@article{villafranca2025edge,
  author  = {Villafranca, A. and Cano, Maria-Dolores},
  title   = {A lightweight edge-{DL} intrusion detection system for {IoT} sustainable smart-agriculture},
  journal = {Internet of Things},
  volume  = {34},
  pages   = {101818},
  year    = {2025},
  doi     = {10.1016/j.iot.2025.101818},
  note    = {doi: \url{https://doi.org/10.1016/j.iot.2025.101818}}
}

@article{benaddi2025lightweight,
  author  = {Benaddi, Hafsa and Jouhari, Mohammed and Elharrouss, Omar},
  title   = {A lightweight hybrid approach for intrusion detection systems using a chi-square feature selection approach in {IoT}},
  journal = {Internet of Things},
  volume  = {32},
  pages   = {101624},
  year    = {2025},
  doi     = {10.1016/j.iot.2025.101624},
  note    = {doi: \url{https://doi.org/10.1016/j.iot.2025.101624}}
}

@article{ortiz2026nas,
  author  = {Ortiz-Garc\'{e}s, Iv\'{a}n and Rom\'{a}n-Ca\~{n}izares, Milton and Palacios, Pablo and Villegas-Ch, William},
  title   = {{NAS}-optimized {tinyML} intrusion detection for ultralow-power {IoT} edge devices},
  journal = {Internet of Things},
  volume  = {39},
  pages   = {102034},
  year    = {2026},
  doi     = {10.1016/j.iot.2026.102034},
  note    = {doi: \url{https://doi.org/10.1016/j.iot.2026.102034}}
}

@article{yu2026sqli,
  author  = {Yu, Fucai and Li, Xusheng and Wu, Yang and Chang, Ziqiang and Fei, Gaolei and Zhai, Xuemeng},
  title   = {Adversarial {SQLi} detection using character-level {CNN} and reinforcement learning},
  journal = {IEEE Transactions on Dependable and Secure Computing},
  volume  = {23},
  pages   = {6906--6923},
  year    = {2026},
  doi     = {10.1109/TDSC.2026.3669652},
  note    = {doi: \url{https://doi.org/10.1109/TDSC.2026.3669652}}
}

@article{shyaa2026igpc,
  author  = {Shyaa, Methaq A. and Ibrahim, Noor Farizah and Zainol, Zurinahni Binti and Abdullah, Rosni and Anbar, Mohammed and Alzubaidi, Laith},
  title   = {{IGPC-MSOS}: A knowledge-preserving transfer learning framework with dynamic mode-switching for handling concept drift in network intrusion detection systems},
  journal = {Knowledge-Based Systems},
  volume  = {337},
  pages   = {115361},
  year    = {2026},
  doi     = {10.1016/j.knosys.2026.115361},
  note    = {doi: \url{https://doi.org/10.1016/j.knosys.2026.115361}}
}

@article{wu2024zeroday,
  author  = {Wu, Yali and Hu, Yanghu and Wang, Junhu and Feng, Mengqi and Dong, Ang and Yang, Yanxi},
  title   = {An active learning framework using deep {Q}-network for zero-day attack detection},
  journal = {Computers \& Security},
  volume  = {139},
  pages   = {103713},
  year    = {2024},
  doi     = {10.1016/j.cose.2024.103713},
  note    = {doi: \url{https://doi.org/10.1016/j.cose.2024.103713}}
}

@article{doriguzzi2024flad,
  author  = {Doriguzzi-Corin, Roberto and Siracusa, Domenico},
  title   = {{FLAD}: Adaptive federated learning for {DDoS} attack detection},
  journal = {Computers \& Security},
  volume  = {137},
  pages   = {103597},
  year    = {2024},
  doi     = {10.1016/j.cose.2023.103597},
  note    = {doi: \url{https://doi.org/10.1016/j.cose.2023.103597}}
}

@article{anley2024robust,
  author  = {Anley, Mulualem Bitew and Genovese, Angelo and Agostinello, Davide and Piuri, Vincenzo},
  title   = {Robust {DDoS} attack detection with adaptive transfer learning},
  journal = {Computers \& Security},
  volume  = {144},
  pages   = {103962},
  year    = {2024},
  doi     = {10.1016/j.cose.2024.103962},
  note    = {doi: \url{https://doi.org/10.1016/j.cose.2024.103962}}
}

@article{anley2025felacs,
  author  = {Anley, Mulualem Bitew and Coscia, Pasquale and Genovese, Angelo and Piuri, Vincenzo},
  title   = {{FELACS}: Federated learning with adaptive client selection for {IoT} {DDoS} attack detection},
  journal = {Computers \& Security},
  volume  = {158},
  pages   = {104642},
  year    = {2025},
  doi     = {10.1016/j.cose.2025.104642},
  note    = {doi: \url{https://doi.org/10.1016/j.cose.2025.104642}}
}

@article{hnamte2024ddos,
  author  = {Hnamte, Vanlalruata and Najar, Ashfaq Ahmad and Nhung-Nguyen, Hong and Hussain, Jamal and Sugali, Manohar Naik},
  title   = {{DDoS} attack detection and mitigation using deep neural network in {SDN} environment},
  journal = {Computers \& Security},
  volume  = {138},
  pages   = {103661},
  year    = {2024},
  doi     = {10.1016/j.cose.2023.103661},
  note    = {doi: \url{https://doi.org/10.1016/j.cose.2023.103661}}
}

@article{fathi2025sqli,
  author  = {Fathi, Kholood Salah and Barakat, Sherif and Rezk, Amira},
  title   = {An effective {SQL} injection detection model using {LSTM} for imbalanced datasets},
  journal = {Computers \& Security},
  volume  = {153},
  pages   = {104391},
  year    = {2025},
  doi     = {10.1016/j.cose.2025.104391},
  note    = {doi: \url{https://doi.org/10.1016/j.cose.2025.104391}}
}

@article{shafir2026nf,
  author  = {Shafir, Lior and Giryes, Raja and Wool, Avishai},
  title   = {Explainable anomaly detection in network traffic using normalizing flows},
  journal = {IEEE Transactions on Networking},
  volume  = {34},
  pages   = {1205--1220},
  year    = {2026},
  doi     = {10.1109/TON.2025.3617580},
  note    = {doi: \url{https://doi.org/10.1109/TON.2025.3617580}}
}

@article{rajkumar2025deepelm,
  author  = {Rajkumar, K. and Shalinie, S. Mercy},
  title   = {Semi-supervised deep-{ELM} for {DDoS} attack detection and mitigation using the {OptimalLink} model in {IoT} networks},
  journal = {Computers \& Security},
  volume  = {152},
  pages   = {104323},
  year    = {2025},
  doi     = {10.1016/j.cose.2025.104323},
  note    = {doi: \url{https://doi.org/10.1016/j.cose.2025.104323}}
}

@article{malini2024sdn,
  author  = {Malini, P. and Kavitha, K. R.},
  title   = {An efficient deep learning mechanisms for {IoT}/non-{IoT} devices classification and attack detection in {SDN}-enabled smart environment},
  journal = {Computers \& Security},
  volume  = {141},
  pages   = {103818},
  year    = {2024},
  doi     = {10.1016/j.cose.2024.103818},
  note    = {doi: \url{https://doi.org/10.1016/j.cose.2024.103818}}
}

@article{awad2025ensemble,
  author  = {Awad, Zeinab and Zakaria, Magdy and Hassan, Rasha},
  title   = {An enhanced ensemble defense framework for boosting adversarial robustness of intrusion detection systems},
  journal = {Scientific Reports},
  volume  = {15},
  pages   = {14177},
  year    = {2025},
  doi     = {10.1038/s41598-025-94023-z},
  note    = {doi: \url{https://doi.org/10.1038/s41598-025-94023-z}}
}

@article{chang1994stability,
  author  = {Chang, Cheng-Shang},
  title   = {Stability, queue length, and delay of deterministic and stochastic queueing networks},
  journal = {IEEE Transactions on Automatic Control},
  volume  = {39},
  pages   = {913--931},
  year    = {1994},
  doi     = {10.1109/9.284868},
  note    = {doi: \url{https://doi.org/10.1109/9.284868}}
}
\end{document}